\documentclass[preprint,authoryear, 12pt]{elsarticle}
\usepackage{mathrsfs}
\usepackage{amsmath,amssymb}
\usepackage{booktabs,array,tabularx}
\numberwithin{equation}{section}
\usepackage{graphicx}
\usepackage{subfigure}
\usepackage {comment}
\usepackage{mathtools}
\usepackage{amsfonts}
\usepackage{cases}
\usepackage{color}
\usepackage{bbm}
\usepackage{enumerate}
\makeatother

\usepackage[amsmath,thmmarks]{ntheorem}
{
\theoremstyle{nonumberplain}
\theoremheaderfont{\bfseries}
\theorembodyfont{\normalfont}
\theoremsymbol{\mbox{$\Box$}}
\newtheorem{proof}{Proof}
}
\newtheorem{theorem}{Theorem}[section]
\newtheorem{lemma}{Lemma}[section]
\newtheorem{definition}{Definition}[section]
\newtheorem{remark}{Remark}[section]
\newtheorem{proposition}{Proposition}[section]

\newtheorem{corollary}{Corollary}[section]

\newcommand{\E}{\mathbb E}
\newcommand{\dd}{\,\mathrm d}

\usepackage{titlesec}

\usepackage{geometry}
\journal{}

\begin{document}
\begin{frontmatter}
\title{Epstein--Zin utility maximization over a finite horizon in unbounded financial markets}
\author[math1]{Shengjun Fan}
\ead{shengjunfan@cumt.edu.cn}
\author[math2]{Ying Hu}
\ead{ying.hu@univ-rennes1.fr}
\author[math3]{Shanjian Tang}
\ead{sjtang@fudan.edu.cn}
\author[math1]{Dejian Tian\corref{correspondingauthor}}
\ead{djtian@cumt.edu.cn}
\address[math1]{School of Mathematics, China University of Mining and Technology, Xuzhou, P.R. China}
\address[math2]{Univ. Rennes, CNRS, IRMAR - UMR 6625, Rennes, F-35000, France}
\address[math3]{Department of Finance and Control Sciences, School of Mathematical Sciences, Fudan University,
Shanghai 200433, China}

\cortext[correspondingauthor]{Corresponding author}

\begin{abstract}
We study finite horizon consumption and investment under Epstein--Zin preferences in incomplete non-Markovian markets with unbounded coefficients.  We establish well-posedness, monotonicity, and concavity of the recursive utility under explicit consumption moment conditions.  A comparison result for the transformed utility equation reduces verification to the class $(D)$ property of the normalized candidate utility.  When relative risk aversion exceeds one and the elasticity of intertemporal substitution is less than one, a direct entropy estimate establishes this property by exploiting the damping effect of consumption. Weighted power estimates verify optimality of the feedback strategy within the prescribed admissible class across all four preference regimes, including the time-additive case. The result holds under a single high-order finite exponential moment condition on the integrated market coefficients, together with regime-specific assumptions on the risk-free rate. Under stronger exponential moment conditions, mutual admissibility of feedback strategies and the martingale optimality principle yield uniqueness of the characterizing backward stochastic differential equation in the indicated solution class.
\end{abstract}

\end{frontmatter}

\section{Introduction}

Epstein--Zin preferences, introduced by \cite{EZ89} and developed in continuous time by \cite{DE92},  disentangle risk aversion from the elasticity of intertemporal substitution (EIS).  These preferences are widely used in consumption-based asset pricing, for example, see \cite{BY04} and \cite{BKSY14}.  Solving a continuous time optimization problem under these preferences requires showing that recursive utility is well defined for the consumption streams under consideration and that the candidate feedback strategy is admissible and optimal. These tasks become more challenging in non-Markovian markets with unbounded market coefficients.  Additional technical complications arise from the varied ranges of relative risk aversion $\gamma$ and the EIS $\psi$, which produce different behavior of the recursive utility process. In this paper, we investigate optimal consumption and investment over a finite horizon under Epstein--Zin recursive utility within such an incomplete non‑Markovian Brownian market setting. Our analysis encompasses all four parameter regimes where relative risk aversion $0<\gamma\neq1$ and EIS $0<\psi\neq1$ lie either above or below unity, including the time‑additive power specification $\beta=(1-\gamma)/(1-1/\psi)=1$.

Classical approaches to consumption and investment problems include the dynamic programming method of \cite{M71}, the martingale approach of \cite{KLS87}, and the convex duality technique of \cite{KS99}. For recursive preferences, \cite{SS99,SS03,SS05} developed utility gradient methods that apply  to non-Markovian markets. \cite{SS99} analyzed  homothetic Epstein--Zin specifications  under $\beta>0$. Within a general semimartingale framework, \cite{SS15} established well-posedness, monotonicity, concavity, and a utility gradient inequality for $\psi>1$ with $\gamma\psi\geq1$ and  $\psi<1$ with $\gamma\psi\leq1$. Both \cite{SS99} and \cite{SS15} worked with consumption streams admitting finite moments of every real order.  \cite{KS14} showed that stochastic differential utility is the continuous time limit of discrete time recursive utility.  For Markovian markets, \cite{KSS13} and \cite{KSS17} investigated optimal consumption and investment under Epstein--Zin preferences via the Hamilton-Jacobi-Bellman (HJB) approach. See also \cite{PZ24} for a related HJB analysis for generalized stochastic differential utility.

For time-additive utility, \cite{HIM05} and \cite{CH11} developed martingale methods built upon backward stochastic differential equations (BSDEs). For Epstein--Zin preferences with $\gamma,\psi>1$, \cite{X17} characterized the candidate strategies via a quadratic BSDE and deployed Lyapunov functions to verify their optimality in Markovian markets with unbounded coefficients. \cite{FT23} extended the BSDE approach to admit general closed portfolio constraints under the same preference regime. \cite{MX18} developed a convex duality framework and verified optimality in non-Markovian markets with bounded market coefficients for the two cases $\psi>1$ with $\gamma\psi\geq1$ and $\psi<1$ with $\gamma\psi\leq1$. They also considered Markovian markets with unbounded coefficients under  $\gamma,\psi>1$.

The closest results for unbounded non-Markovian markets are due to \cite{HLT26} and \cite{FTZ26}. Both use quadratic BSDE estimates to control the entropy of the stochastic exponential $L$ associated with the feedback strategy. The former deals with $\psi>1$ for either range of risk aversion at a zero risk-free rate, and the latter considers $\gamma,\psi>1$ with a stochastic risk-free rate bounded below. The unbounded non-Markovian problem with $\psi<1$ is left \textit{open} in Chapter~7 of \cite{HLT26}.  When $\gamma>1$, the available upper bound on the BSDE solution does not control the consumption term in the entropy estimate for $L$. When $\gamma<1$, the consumption factor may amplify $L$, so uniform integrability of $L$ alone does not ensure the class $(D)$ property of the candidate utility. We address both difficulties in the absence of portfolio constraints. Our main contributions are as follows.

First, we establish well-posedness, monotonicity, and concavity of Epstein--Zin utility under explicit consumption moment conditions (Propositions~\ref{pro:EZ-exist}--\ref{pro:concavity}). The required orders depend on $\beta$ and relax the all orders moment assumptions of \cite{SS99} and \cite{SS15} in their respective regimes. For $\beta>1$, \cite{HLT26} used a minimal solution formulation in Case~$(ii)$. Lemma~\ref{lem:positivecomparison} uses the power transformation of \cite{FHT26b} to establish comparison for the transformed utility BSDE and uniqueness among its positive class $(D)$ solutions. This comparison admits a common martingale optimality principle for all four regimes (Proposition~\ref{pro:principle}). For a given solution of the characterizing BSDE, admissibility requires well-defined recursive utility and a candidate utility of class $(D)$. Theorem~\ref{thm:N-verify} shows that the class $(D)$ property of the normalized candidate utility $N$ ensures that the feedback consumption has well-defined utility and that the feedback strategy is optimal.

 
Second, in contrast to the entropy arguments of \cite{HLT26} and \cite{FTZ26}, which estimate the stochastic exponential $L$, we work directly with the normalized candidate utility $N$ in Case~$(iii)$, keeping the stochastic exponential and consumption factor together.  Applying It\^o's formula to the  product of discounted normalized candidate utility $\bar N$ and $Y$, one can combine the two consumption terms into  $g(Y)(1+\psi Y)$.  By virtue of the exponential form of $g$, one can obtain the entropy estimate.  Theorem~\ref{thm:entropy} establishes the class~$(D)$ property of $N$ under a joint exponential moment condition on the supremum of $Y^+$ and the time integral of $r^{-}$.  In Case~$(iv)$, Corollary~\ref{cor:bmo} derives a separate verification criterion using a uniform conditional exponential bound and BMO estimates.


Third, we construct weighted power estimates to verify optimality for all four preference regimes. Theorems~\ref{th:main} and~\ref{thm:power1} establish optimality of the feedback strategy under a single unconditional exponential moment condition $\mathbb E[e^{p\int_0^T(|r_t|+|\theta_t|^2)\dd t}] <+\infty$ for some sufficiently large finite $p$, depending on the preference regime.  The risk-free rate may be unbounded above and below in Cases~$(ii)$--$(iv)$, while Case~$(i)$ requires a deterministic lower bound. The weighted power estimates control a moment of $N$ with order greater than one uniformly over stopping times, so $N$ belongs to class~$(D)$.  While earlier uniqueness proofs are based on direct estimates of the difference between BSDE solutions, we establish uniqueness through the underlying optimization problem (Theorem~\ref{uniqueness}). Under strengthened exponential moment conditions, the weighted power estimates provide mutual admissibility of the feedback strategies, which allows us to apply the martingale optimality principle to establish uniqueness.  Section~\ref{sec:examples} illustrates the exponential moment conditions in a stochastic volatility model.

For infinite horizon, \cite{HHJ23a,HHJ23b,HHJ25} developed the theory of Epstein--Zin utility and verified optimality in Black-Scholes markets for $\beta>0$ and $\beta\neq 1$.  They introduced the notion of a proper utility process to address non-uniqueness when $\beta>1$.  \cite{S26} studied the case $\beta<0$ and verified optimality in a Merton problem.  \cite{MMS20} and \cite{HHT26} studied optimal consumption and investment with transaction costs under Epstein--Zin preferences.  The former focused on $\gamma>1$ and the latter considered  $\beta>0$.   All these studies obtain their optimization results  under Markovian assumptions.   For possibly unbounded random horizons, \cite{AH23} developed a BSDE approach to the consumption and investment problem when $\gamma,\psi>1$.

The paper is organized as follows. Section~\ref{sec:2}  investigates the well-posedness and qualitative properties of recursive utility.  Section~\ref{sec:3} then formulates the market framework and establishes the martingale optimality principle. In Section~\ref{sec:bsde}, we derive BSDE estimates and prove the conditional verification theorem, while Section~\ref{sec:5} develops the direct entropy method and BMO verification criteria. In Section~\ref{sec:power}, we construct weighted power estimates,  and deploy them for  the optimality verification and uniqueness of the characterizing BSDE.  A brief illustration is provided in Section~\ref{sec:examples}.  Section~\ref{sec:8} concludes the paper.  Some arguments are deferred to the Appendix.

 \section{The well-posedness of Epstein--Zin preferences}\label{sec:2}

Consider a finite time horizon $T<+\infty$. Let $(\Omega,\mathscr{F},(\mathscr{F}_t)_{t\in[0,T]},\mathbb{P})$ be a filtered probability space, where $\left(\mathscr{F}_t\right)_{t\in[0,T]}$ is the natural filtration generated by a $d$-dimensional standard Brownian motion $B$, and it is assumed to satisfy the usual hypotheses of completeness and right-continuity.

Let $\mathcal C$ denote the class of nonnegative progressively measurable consumption streams $c$ on $[0,T]$ with $0<c_T<+\infty$ almost surely. Here,  $c_t$ represents the running consumption rate at time $t<T$, whereas $c_T$ stands for the lump-sum consumption at the terminal date $T$.  The agent's preferences over consumption streams in $\mathcal{C}$ are described by a continuous time stochastic differential utility of Epstein--Zin type.    For a given consumption stream $c\in\mathcal C$, an Epstein--Zin utility process is an adapted process $U^c$ satisfying the recursive relation
\begin{equation}\label{eq:EZutility}
U_t^c = \mathbb{E}\left[ \int_t^T f\big(c_s,U_s^c\big) \dd s + u(c_T) ~\big|~ \mathscr{F}_t \right], \qquad t\in[0,T],
\end{equation}
where we require $\mathbb{E}[|u(c_T)|+\int_0^T|f(c_s,U_s^c)|\dd s]<+\infty$. Here,  the aggregator $f$ and  the terminal utility function $u$  are  defined respectively by
\begin{align}\label{eq:aggregator}
f(c,v)= b \frac{c^{1-\frac{1}{\psi}}}{1-\frac{1}{\psi}} \big((1-\gamma)v\big)^{1-\frac{1}{\beta}} - \delta\beta v,  \quad u(c) = \frac{c^{1-\gamma}}{1-\gamma},  \quad \textrm{~for~}  (1-\gamma)v>0,
\end{align}
and the aggregator is defined for $c>0$ and extends continuously to $c=0$ when $\psi>1$. Here,  $b>0$, $\delta>0$ is the discount rate, $0<\gamma\neq1$ is the relative risk aversion coefficient, and $0<\psi\neq1$ is the elasticity of intertemporal substitution (EIS) and $$\beta= \frac{1-\gamma}{1-1/\psi}.$$  
Table~\ref{tab:preference-regimes} summarizes the preference regimes and the corresponding ranges of $\beta$. 
\begin{table}[htbp]
\centering
\caption{Parameter regimes for Epstein--Zin preferences}
\vspace{0.1in}
\label{tab:preference-regimes}
\renewcommand{\arraystretch}{1.1}
\setlength{\tabcolsep}{9pt}
\begin{tabular}{@{}ccc@{}}
\toprule
Range of $\beta$ & Parameters with $\psi>1$ & Parameters with $0<\psi<1$\\
\midrule $\beta<0$ & $\psi>1,\quad\gamma>1$ & $0<\psi<1,\quad0<\gamma<1$\\
\midrule $0<\beta<1$ & $\psi>1,\quad1/\psi<\gamma<1$ & $0<\psi<1,\quad1<\gamma<1/\psi$\\
\midrule $\beta=1$ & $\psi>1,\quad\gamma=1/\psi<1$ & $0<\psi<1,\quad\gamma=1/\psi>1$\\
\midrule $\beta>1$ & $\psi>1,\quad0<\gamma<1/\psi$ & $0<\psi<1,\quad\gamma>1/\psi$\\
\bottomrule
\end{tabular}
\end{table}
\begin{remark}
When $\gamma\psi=1$ or equivalently $\beta=1$,   the Epstein--Zin recursive utility model can be reduced to the classical CRRA utility model by  taking $b=1$.  More precisely, 
\begin{align*}
U_t^c = \mathbb{E}\left[ \int_t^T e^{-\delta (s-t)}u(c_{s}) \dd s + e^{-\delta (T-t)}u(c_{T})\big|~\mathscr{F}_t \right], \qquad t\in[0,T].
\end{align*}
\end{remark}

A consumption stream $c\in\mathcal C$ is called \textit{admissible} if \eqref{eq:EZutility} admits a continuous adapted solution $U^c$ of class $(D)$ such that $(1-\gamma) U^c>0$.  The class of all such consumption streams is denoted by $\mathcal C_a$.  Recall that a process is of class $(D)$ if its values at all $[0,T]$-valued stopping times form a uniformly integrable family.  For $c\in\mathcal C_a$,  the recursive relation is equivalent to the \textit{utility BSDE} \begin{align}\label{eq:BSDE-EZ} 
U_t^c =u(c_T)+ \int_t^T f\big(c_s,U_s^c\big)  \dd s-\int_{t}^{T}Z_{s}^{c} \cdot \dd B_{s}, \qquad t\in[0,T].
\end{align}
Similar to \cite{X17},  we perform a transformation for BSDE \eqref{eq:BSDE-EZ} by using $(Y_{s}, Z_{s}):=e^{-\delta \beta s}(1-\gamma)(U_{s}^{c}, Z^{c}_{s})$. The \textit{transformed utility BSDE} is
\begin{align}\label{eq:BSDE-EZ-trans}
Y_t =e^{-\delta \beta T}c_{T}^{1-\gamma}+ \int_t^T F\big(s, c_s,Y_s\big) \dd s-\int_{t}^{T}Z_{s}\cdot \dd B_{s}, \qquad t\in[0,T],
\end{align}where the transformed generator is \begin{align}\label{eq:F-generatorfunction}
F(s, c, y)=b\beta e^{-\delta s}c^{1-1/\psi}y^{1-1/\beta},\quad y>0.\end{align}
The following Proposition \ref{pro:EZ-exist} provides sufficient integrability conditions on $c$ for membership in $\mathcal C_a$.  It also  establishes the well‑posedness of Epstein‑Zin recursive utility for $\beta<0$, $0<\beta<1$, and $\beta\geq1$, respectively.  See \ref{app:utilityproperties} for its proof.

\begin{proposition}\label{pro:EZ-exist}
Suppose the consumption stream $c\in\mathcal{C}$  satisfies the relevant condition below, depending on the value of $\beta$,
\begin{itemize}
\item[(a)]  $\beta<0$,   $\mathbb{E}[c_{T}^{1-\gamma}+\int_0^T c_t^{1-\frac{1}{\psi}} \dd t]<+\infty$; 
\item[(b)] $0<\beta<1$,   $\mathbb{E}[c_{T}^{1-\frac{1}{\psi}}+\int_0^T c_t^{1-\frac{1}{\psi}} \dd t]<+\infty$;
\item[(c)] $\beta\geq1$,  $\mathbb{E}[c_{T}^{1-\gamma}+\int_0^T c_t^{1-\gamma} \dd t]<+\infty$.
\end{itemize}
Then the utility BSDE \eqref{eq:BSDE-EZ} admits  a unique solution $(U^{c}, Z^{c})$ such that $U^c$ is continuous and of class $(D)$, $(1-\gamma)U^c>0$, and  $\int_{0}^{T}|Z_{s}^{c}|^{2}\dd s<+\infty$, a.s.  Moreover, $\mathbb{E}[\int_0^T|f(c_t,U_t^c)|\dd t]<+\infty$. In particular, $c\in\mathcal C_a$.
\end{proposition}

Under the same integrability conditions on consumption streams as in Proposition~\ref{pro:EZ-exist}, by an auxiliary comparison principle  Lemma~\ref{lem:positivecomparison} in \ref{app:utilityproperties}, we can also establish comparison of consumption streams and concavity properties of the utility process $U^c$.  The proofs are given in \ref{app:utilityproperties}.

\begin{proposition}\label{pro:c-comparison}(Comparison of consumption streams) 
Let $c,\bar c\in\mathcal{C}$,  and suppose they satisfy the conditions in Proposition \ref{pro:EZ-exist}.  If 
\begin{equation*}
c_t\ge\bar c_t\quad\dd t\otimes\dd\mathbb{P}\text{-a.e.}   \quad \text{and} \quad c_T\ge\bar c_T\quad\mathbb{P}\text{-a.s.}, 
\end{equation*}then $\mathbb{P}\text{-a.s.}$, $U_t^c\ge U_t^{\bar c}$ for all $t\in[0,T]$.
\end{proposition}

\begin{proposition}\label{pro:concavity}(Concavity)
Let $c^{1},c^{2}\in\mathcal{C}$,  and suppose they satisfy the conditions in Proposition \ref{pro:EZ-exist}.   For every  $\lambda\in[0,1]$, define
 \begin{equation*}
c_t^\lambda=\lambda c^{1}_t+(1-\lambda) c^{2}_t,  \quad t\in[0,T].
\end{equation*}
Then $c^\lambda$ satisfies the corresponding integral condition, i.e., each of the three sufficient consumption domains is convex.   Moreover,  $\mathbb{P}\text{-a.s.}$, $U_t^{c^\lambda}\ge\lambda U_t^{c^{1}}+(1-\lambda)U_t^{c^{2}}$ for all $t\in[0,T]$. 
\end{proposition}

\begin{remark}
The preceding results provide a common framework for  well-posedness, monotonicity, and concavity of Epstein--Zin utility under explicit moment conditions on consumption streams. We compare our consumption conditions with those in the earlier literature, as reviewed in \cite{MX18}.  The consumption conditions in \cite{SS99} and \cite{SS15} required
$$\mathbb E\Big[ \int_0^T c_t^p\,\dd t+c_T^p \Big]<+\infty \qquad\text{for every }p\in\mathbb R.
$$In the intersecting parameter ranges,  our conditions replace these all order moment requirements with the moment conditions specified in Proposition~\ref{pro:EZ-exist}.  Besides, \cite{SS15} allowed a general filtration, whereas we work in a Brownian setting here.

Similar weaker consumption conditions have already been used in \cite{X17}, and  \cite{HLT26}. For $\gamma,\psi>1$, condition (a) coincides with that of \cite{X17}, which also established concavity of utility.   \cite{HLT26} dealt  with the regime $\psi>1$ under the corresponding moment conditions, with a minimal solution formulation when $\beta>1$.  Our formulation incorporates these existing cases, covers the corresponding regimes with $\psi<1$, and includes $\beta=1$.  For $\beta>1$, the result in \cite{FHT26b} ensures uniqueness among positive class $(D)$ solutions of the transformed utility BSDE.

Furthermore, Propositions~\ref{pro:c-comparison} and~\ref{pro:concavity} establish monotonicity and concavity under the same consumption integrability conditions  as in Proposition~\ref{pro:EZ-exist}.  These results provide a unified framework for all  parameter regimes, incorporating the weaker moment conditions from earlier studies in their respective ranges.
\end{remark}

\section{Consumption and investment optimization under Epstein--Zin utility}\label{sec:3}

In this section, we formulate the consumption and investment optimization problem under Epstein--Zin utility in a non-Markovian financial market. 

\subsection{The non-Markovian model setup}

Consider a financial market consisting of a risk-free asset and $n\leq d$ stocks satisfying
\begin{equation*}
 \dd S_t^0=r_t S_t^0\dd t,\qquad
 \dd S_t=\operatorname{diag}(S_t)[(r_t\mathbf1+\mu_t)\dd t+\sigma_t\dd B_t].
\end{equation*}
The market coefficients are predictable processes and need not be Markovian.  Here,  $r$, $\mu$, and $\sigma$ denote the risk-free rate, excess return, and volatility processes, taking values in $\mathbb{R}$, $\mathbb{R}^{n}$, and $\mathbb{R}^{n\times d}$, respectively.  We further assume that $\sigma$ has full row rank. Its covariance matrix $\Sigma_t:=\sigma_t\sigma_t^\top$ is then positive definite and hence invertible. Define the market price of risk by
\begin{equation*}
 \theta_t=\sigma_t^\top\Sigma_t^{-1}\mu_t, \quad t\in[0,T].
\end{equation*}
Then $\sigma_t\theta_t=\mu_t$ and $|\theta_t|^2=\mu_t^\top\Sigma_t^{-1}\mu_t$.   Throughout the whole paper, we assume that
\begin{equation}\label{eq:pathint}
 \int_0^T \big(|r_t|+|\theta_t|^2\big)\dd t<+\infty \qquad \mathbb{P}\text{-a.s.}
\end{equation}We also assume $\int_0^T\|\sigma_t\|_{\mathrm F}^2\dd t<+\infty$ almost surely, where $\|\cdot\|_{\mathrm F}$ is the Frobenius norm. Together with $\mu=\sigma\theta$ and \eqref{eq:pathint}, it ensures that the stock price equations are well defined.

Let $\pi$ denote the $\mathbb{R}^{n}$-valued predictable process of stock portfolio weights and $\kappa$ the nonnegative, progressively measurable consumption rate per unit of wealth.  We assume that
\begin{align}\label{eq:integstrategy}
 \int_0^T\big(|\sigma_t^\top\pi_t|^2+\kappa_t\big)\dd t<+\infty \qquad\mathbb{P}\text{-a.s.}
\end{align}When $\psi<1$, we further require $\kappa_t>0$ for $\dd t\otimes\dd\mathbb{P}$-almost every $(t,\omega)$.  For initial wealth $x>0$,  let $X^{\pi,\kappa}$ denote the wealth process of the strategy $(\pi,\kappa)$.  We also write $X$ whenever no ambiguity arises.  It satisfies
\begin{equation}\label{eq:wealth}
 \frac{\dd X_t}{X_t} =\bigl(r_t+\pi_t^\top\mu_t-\kappa_t\bigr)\dd t+\pi_t^\top\sigma_t\dd B_t,\qquad X_0=x.
\end{equation}
By $\mu=\sigma\theta$ and the Cauchy-Schwarz inequality, $\int_0^T|\pi_t^\top\mu_t|\dd t<+\infty$ almost surely. Therefore, the solution of \eqref{eq:wealth} is given by
\begin{equation*}
 X_t=x\exp\left(
 \int_0^t\big(r_s+\pi_s^\top\mu_s-\kappa_s -\frac{1}{2}|\sigma_s^\top\pi_s|^2\big)\dd s+\int_0^t\pi_s^\top\sigma_s\dd B_s\right)>0, \quad t\in[0,T].
\end{equation*}
We set $c_t=\kappa_tX_t$ for $t\in[0,T)$ and $c_T=X_T$.

\begin{remark}
At time $T$, the investor allocates all remaining wealth $X_T$ to the terminal consumption $c_T=X_T$. The ratio $\kappa_t$ governs running consumption  for $t<T$, so its value at $T$ is irrelevant. For this distinction between running consumption and terminal wealth, see \cite{X17} or \cite{MX18}.
\end{remark}

For a strategy $(\pi,\kappa)$,  whose associated consumption stream $c$ belongs to $\mathcal C_a$,  write $U^{\pi,\kappa}:=U^c$ for its utility process. Then, we have
\begin{equation*}
 U_t^{\pi,\kappa}=u(X_T)+\int_t^T f(c_s,U_s^{\pi,\kappa})\dd s -\int_t^T Z_s^{\pi,\kappa}\cdot\dd B_s, \qquad t\in[0,T].
\end{equation*}

To formulate the optimization problem, fix a continuous adapted process $Y$ with $Y_T=0$, to be determined through the martingale approach.  Here,  $Y$ is distinct from the transformed utility process in Section~\ref{sec:2}. For initial wealth $x>0$, the investor's objective is
\begin{equation}\label{eq:objective}
 V(x)=\sup_{(\pi,\kappa)\in\mathcal A_D(Y;x)}U_0^{\pi,\kappa},
\end{equation}where the admissible class $\mathcal A_D(Y;x)$ is defined below. 

\begin{definition}\label{def:admD}
For the above process $Y$ and initial wealth $x>0$, let $\mathcal A_D(Y;x)$ consist of the strategies $(\pi,\kappa)$ specified above, satisfying \eqref{eq:integstrategy} and $\kappa>0$ $\dd t\otimes\dd\mathbb P$-a.e. when $\psi<1$, whose associated wealth $X$ remains strictly positive on $[0,T]$ almost surely, and whose consumption $c$ satisfies
\begin{equation}\label{eq:Dcondition}
 c\in\mathcal C_a \text{~~and~~}X^{1-\gamma}e^Y\text{ is of class }(D).
\end{equation}
\end{definition}

For a fixed $Y$, the value $V(x)$ in \eqref{eq:objective} is taken over $\mathcal A_D(Y;x)$. All statements of optimality below refer to this admissible class. Lemma~\ref{lem:positivecomparison} ensures uniqueness of the utility process for each $c\in\mathcal C_a$.

\begin{remark}
$\mathcal C_a$ ensures that the Epstein--Zin utility process is of class $(D)$ and its aggregator is integrable, while the second condition in \eqref{eq:Dcondition} imposes class $(D)$ on the candidate utility process, following the
admissibility formulation of \cite{X17}.  
\end{remark}

We next use the martingale approach to derive the characterizing BSDE for \eqref{eq:objective} and the candidate feedback strategy.

\subsection{The characterizing BSDE and the martingale optimality principle}
Following the martingale approach in \cite{HIM05} and \cite{X17}, we seek a \textit{candidate utility process} of the form $\mathcal U_t^{\pi,\kappa}=u(X_t^{\pi,\kappa})e^{Y_t}$, where
$$\dd Y_t=-\mathcal H(t,Y_t,Z_t)\dd t+Z_t\cdot\dd B_t, \qquad Y_T=0,$$
so that $\mathcal U_T^{\pi,\kappa}=u(X_T^{\pi,\kappa})$.  We write $X$ in place of  $X^{\pi,\kappa}$ whenever the strategy is clearly understood.  Define the associated process
\begin{equation*}
 G_t^{\pi,\kappa}=\mathcal U_t^{\pi,\kappa}+\int_0^t f(c_s,\mathcal U_s^{\pi,\kappa})\dd s, \quad t\in[0,T].
\end{equation*}

We choose $\mathcal H$ so that the drift of $G^{\pi,\kappa}$ is nonpositive for every strategy and vanishes at the candidate feedback strategy.  By It\^o's formula, the drift term of $G^{\pi,\kappa}$, divided by the positive factor $X^{1-\gamma}e^Y$, is
\begin{align}\label{eq:drift}
r+ \pi^\top(\mu+\sigma Z)-\frac{\gamma}{2}\pi^\top\Sigma\pi-\kappa+\frac{b\kappa^{1-1/\psi}e^{-\frac{Y}{\beta}}}{1-1/\psi}+\frac{\frac12|Z|^2-\mathcal H(t,Y,Z)-\delta\beta}{1-\gamma},
\end{align}where time subscripts are suppressed. For fixed $(Y,Z)$, the above term is strictly concave in $\pi$ and $\kappa$,  which yields the unique maximizers 
\begin{equation}\label{eq:controls}
 \pi_t^*=\frac1\gamma\Sigma_t^{-1}(\mu_t+\sigma_tZ_t)\text{~~and~~} \kappa_t^*=b^\psi e^{-\psi Y_t/\beta}.
\end{equation}
$(\pi^{*}, \kappa^{*})$ is the \textit{candidate feedback strategy}, with consumption $c_t^*=\kappa_t^*X_t^{*}$ for $t<T$ and $c_T^*=X_T^{*}$. This derivation remains valid over the stated preference regimes for either sign of $\beta$, including $\beta=1$.

Substituting \eqref{eq:controls} into \eqref{eq:drift}, we set the maximal drift to zero. This determines the generator $\mathcal H$ and yields the characterizing  BSDE for the optimization problem
\begin{equation}\label{eq:mainbsde}
 Y_t=\int_t^T\mathcal H(s,Y_s,Z_s)\dd s-\int_t^T Z_s\cdot\dd B_s,
 \qquad t\in[0,T],
\end{equation}
where $\mathcal H(t,y,z)=h(t,z)+g(y)$ and
\begin{align}
 h(t,z)&=\frac{1}{2}|z|^2+(1-\gamma)r_t-\delta\beta+\frac{1-\gamma}{2\gamma}(\mu_t+\sigma_tz)^\top\Sigma_t^{-1}(\mu_t+\sigma_tz), \label{eq:h-generator}\\
 g(y)&=b^\psi\frac{\beta}{\psi}e^{-\frac{\psi}{\beta} y}.  \label{eq:g}
\end{align}Section~\ref{sec:bsde} will establish existence and estimates for the characterizing BSDE.


The following proposition,  proved in \ref{app:bsde}, uses the comparison lemma to show that  the candidate utility process dominates the corresponding utility process  for every admissible strategy.  Besides, the proposition verifies optimality of the
feedback strategy when $c^*\in\mathcal C_a$ and the candidate
utility is of class $(D)$.

\begin{proposition}\label{pro:principle}(Martingale optimality principle)
Suppose \eqref{eq:pathint} holds and fix initial wealth $x>0$.  Let $(Y,Z)$ solve \eqref{eq:mainbsde}, with $Y$ continuous and $\int_0^T|Z_t|^2\dd t<+\infty$ almost surely. Then the following statements hold.
\begin{enumerate}
\item[$(i)$] For every $(\pi,\kappa)\in\mathcal A_D(Y;x)$, $G^{\pi,\kappa}$ is a local supermartingale and
\begin{equation}\label{eq:dominate}
 U_t^{\pi,\kappa}\le\mathcal U_t^{\pi,\kappa}, \qquad 0\le t\le T,\quad\mathbb P\text{-a.s.}
\end{equation}In particular, $U_0^{\pi,\kappa}\le u(x)e^{Y_0}$.
\item[$(ii)$] For the candidate feedback strategy \eqref{eq:controls}, $G^{\pi^*,\kappa^*}$ is a local martingale. If, in addition, $c^*\in\mathcal C_a$ and $\mathcal U^{\pi^*,\kappa^*}$ is of class $(D)$, then the feedback strategy belongs to $\mathcal A_D(Y;x)$, is optimal, and satisfies
\begin{equation}\label{eq:optimalutility}
 U_t^{\pi^*,\kappa^*}=\mathcal U_t^{\pi^*,\kappa^*}=u(X_t^*)e^{Y_t},\qquad 0\le t\le T,\quad\mathbb P\text{-a.s.},
\end{equation}where $X^*:=X^{\pi^*,\kappa^*}$ is the corresponding optimal wealth process.   Consequently,  $V(x)=U_0^{\pi^*,\kappa^*}=u(x)e^{Y_0}$. Moreover, $G^{\pi^*,\kappa^*}$ is a uniformly integrable martingale.
\end{enumerate}
\end{proposition}

\begin{remark}
Proposition~\ref{pro:principle} applies to all the stated preference regimes, including $\beta=1$. Under the pathwise market condition \eqref{eq:pathint},  we require only a solution $(Y,Z)$ of  BSDE \eqref{eq:mainbsde} with $Y$ continuous and $\int_0^T|Z_t|^2\dd t<+\infty$ almost surely, and the admissibility conditions in Definition~\ref{def:admD}. 
In particular, no additional exponential moment assumptions on the integrated market coefficients or $Y$ are needed.

Theorem~\ref{thm:N-verify} shows that the class $(D)$ property
of the candidate feedback utility also ensures $c^*\in\mathcal C_a$.  In sections \ref{sec:5} and \ref{sec:power},  we will introduce some stronger moment conditions on  integrated market coefficients to verify this admissibility.  Uniqueness of characterizing BSDE \eqref{eq:mainbsde} is considered separately in subsection~\ref{subsec:uniqueness}.
\end{remark}

\section{BSDE estimates and verification}\label{sec:bsde}

We first establish existence and estimates for the characterizing BSDE \eqref{eq:mainbsde}. We then reduce verification to the class $(D)$ property of the normalized candidate utility $N$,  defined in \eqref{eq:N}.

\subsection{Existence and estimates for the characterizing BSDE}

Recall the generator of BSDE \eqref{eq:mainbsde} is $\mathcal H(t,y,z)=h(t,z)+g(y)$, and $h$ and $g$ are specifically defined in  \eqref{eq:h-generator} and \eqref{eq:g} respectively.  To make the quadratic structure of $h$ explicit, set
$$\mathsf M_t=I_d+\frac{1-\gamma}{\gamma}\sigma_t^\top\Sigma_t^{-1}\sigma_t.$$We can rewrite $h$ as 
\begin{align}\label{eq:h-M}
 h(t,z)=\frac{1}{2}z^\top\mathsf M_tz+\frac{1-\gamma}{\gamma}\theta_t\cdot z+\frac{1-\gamma}{2\gamma}|\theta_t|^2+(1-\gamma)r_t-\delta\beta.
\end{align}
Since the matrix $\sigma_t^\top\Sigma_t^{-1}\sigma_t$ is symmetric and idempotent,   its eigenvalues belong to $\{0,1\}$. Consequently, every eigenvalue of $\mathsf M_t$ belongs to $\{1,1/\gamma\}$.

By the Rayleigh-Ritz theorem for the symmetric matrix $\mathsf M$, we have
\begin{align}\label{eq:Mz2}
\min\big\{1,\frac{1}{\gamma}\big\}|z|^2\leq z^\top\mathsf M_tz\leq\max\big\{1,\frac{1}{\gamma}\big\}|z|^2. 
\end{align}Therefore, $\mathcal{H}$ has quadratic growth in $z$ and is decreasing in $y$.

Set $\Lambda_t=\int_0^t(1+|r_s|+|\theta_s|^2)\dd s$, $t\in[0,T]$, and define  the constant$$C_{\mathrm{ez}}=\max\big\{1,\ \gamma-1,\ \frac{2-\gamma}{\gamma}\big\},$$which depends only on $\gamma$. Define the nonnegative processes $a_1$ and $a_2$ as follows
\begin{align*}
 a_{1t}&=\left((1-\gamma)r_t+g(0)-\delta\beta+\frac{(1-\gamma)^+}{\gamma}|\theta_t|^2\right)^+,\\
 a_{2t}&=\left((1-\gamma)r_t+g(0)-\delta\beta-\frac{(\gamma-1)^+}{2}|\theta_t|^2\right)^-.
\end{align*}
Set $a_t=\max\{a_{1t},a_{2t}\}$.  Define the following process in terms of the market coefficients
\begin{align}\label{eq:m-a-bound}
m_t=|1-\gamma|\cdot|r_t|+(\frac{(1-\gamma)^+}{\gamma}+\frac{(\gamma-1)^+}{2})|\theta_t|^2.
\end{align}After carefully analyzing the structure of $\mathcal{H}$, we obtain 
the following proposition (see its proof in \ref{app:bsde}), which provides sufficient  conditions on market coefficients ensuring BSDE \eqref{eq:mainbsde} admits a solution with exponential moments of $Y$, by applying the results of \cite{FHT20}.

\begin{proposition}\label{pro:bsdeexist}
For some constant $k>C_{\mathrm{ez}}$,  suppose 
\begin{equation}\label{eq:bsdemoment}
 \E \big[e^{k\int_0^T a_t \dd t}\big]<+\infty.
\end{equation}
Then the characterizing BSDE \eqref{eq:mainbsde} admits  a solution $(Y,Z)$ with $Y$ continuous   and
\begin{equation}\label{eq:bsdeclass}
 \E [e^{kY_*}]<+\infty \text{~~and~~}\E\big[\int_0^T|Z_t|^2\dd t\big]<+\infty,
\end{equation}where $Y_*=\sup_{0\leq t\leq T}|Y_t|$. In particular, \eqref{eq:bsdemoment} holds if $\E[e^{k\int_0^T m_t\dd t}]<+\infty$.
\end{proposition}

\begin{remark}\label{rem:+-Y}
The solution constructed in Proposition~\ref{pro:bsdeexist} also satisfies
\begin{equation}\label{eq:Y-bounds}
 Y_t^+\leq\frac{1}{C_{\mathrm{ez}}}\log\E\big[e^{C_{\mathrm{ez}}\int_t^T a_{1s} \dd s}\mid\mathscr{F}_t\big]\quad\text{and}\quad
Y_t^-\leq\E\big[\int_t^T a_{2s} \dd s\mid\mathscr{F}_t\big].
\end{equation}
Applying It\^o-Tanaka's formula to the positive and negative parts of $Y$, and  using \eqref{eq:onesided},  one can derive these estimates by an exponential test for $Y^+$ as in Proposition~1(i) of \cite{FHT20} and a linear test for $Y^-$.  For related Epstein--Zin estimates, see Chapter~7 in \cite{HLT26} and Proposition~3.1 of \cite{FTZ26}.

In addition, suppose that $r_t\geq-\underline r$ for a deterministic  $\underline r\geq0$, and set $$C_0=|1-\gamma|\underline r+|g(0)-\delta\beta|.$$Then $a_{1t}\leq C_0$ when $\gamma>1$,  and $a_{2t}\leq C_0$ when $0<\gamma<1$. Substituting these bounds into \eqref{eq:Y-bounds}, one gets $Y_t\leq C_0(T-t)$ when $\gamma>1$,   and  $Y_t\geq-C_0(T-t)$ when $0<\gamma<1$.
\end{remark}

\subsection{Verification through the class $(D)$ property}

Let $(Y,Z)$ be a solution of BSDE \eqref{eq:mainbsde} with $Y$ continuous and $\int_0^T|Z_t|^2\dd t<+\infty$ almost surely.  For the candidate feedback strategy $(\pi^*,\kappa^*)$ in \eqref{eq:controls}, denote its wealth and consumption by $X^*$ and $c^*$, and denote $$\mathcal U_t^*:=\mathcal U_t^{\pi^*,\kappa^*}=u(X_t^*)e^{Y_t}.$$

For verification, define the \textit{normalized candidate utility}
\begin{equation}\label{eq:N}
 N_t=\frac{\mathcal U_t^*}{\mathcal U_0^*}=\frac{(X_t^*)^{1-\gamma}e^{Y_t}}{x^{1-\gamma}e^{Y_0}}, \qquad t\in[0,T].
\end{equation}
Clearly,  $N>0$ and $N_0=1$.  Moreover,  $N$ is of class $(D)$ if and only if $(X^*)^{1-\gamma}e^Y$ belongs to class $(D)$.  The following theorem demonstrates  that this property also implies $c^*\in\mathcal C_a$ and suffices for optimality.

\begin{theorem}\label{thm:N-verify}
Suppose $N$ is of class $(D)$.  Then $c^*\in\mathcal C_a$ and the
feedback strategy $(\pi^*,\kappa^*)$ belongs to $\mathcal A_D(Y;x)$
and is optimal. The optimal utility is given by
\eqref{eq:optimalutility}, and $$V(x)=U_0^{\pi^*,\kappa^*}=u(x)e^{Y_0}.$$
\end{theorem}

\begin{proof}
Since $N$ is of class $(D)$, so is $\mathcal U^*=\mathcal U_0^*N$.  In particular, $\mathcal U_T^*=u(X_T^*)$ is integrable. Moreover, $\mathcal U^*$ is continuous and satisfies $(1-\gamma)\mathcal U^*>0$. To establish \eqref{eq:EZutility}, we first claim that \begin{align}\label{eq:fcu}
\E\big[\int_0^T|f(c_t^*,\mathcal U_t^*)|\dd t\big]<+\infty.
\end{align}

By the construction of $G_t^{\pi^{*},\kappa^{*}}$ and \eqref{eq:aggregator}, one has
\begin{align}\label{eq:f-optimal}
 f(c_t^*,\mathcal U_t^*)=\beta(\kappa_t^*-\delta)\mathcal U_t^*,
\end{align}where $\kappa^{*}=\psi g(Y)/\beta$. 
Applying It\^o's formula to $N_t=u(X_t^*)e^{Y_t}/\mathcal U_0^*$ and using \eqref{eq:mainbsde}, one gets 
\begin{equation}\label{eq:Ndynamics}
 \frac{\dd N_t}{N_t}=\beta(\delta-\kappa_t^*)\dd t+q_t\cdot\dd B_t,
\end{equation}where 
\begin{equation}\label{eq:q}
 q_t=Z_t+(1-\gamma)\sigma_t^\top\pi_t^*=\mathsf M_tZ_t+\frac{1-\gamma}{\gamma} \theta_t.
\end{equation}

For $j\geq1$,  define
$$\tau_j=\inf\left\{t\in[0,T]: \int_0^t(N_s^2|q_s|^2+N_s\kappa_s^*)\dd s\geq j\right\}\wedge T.$$Then $\tau_j\uparrow T$ almost surely. From \eqref{eq:Ndynamics}, one obtains that $$\beta\E\big[\int_0^{\tau_j}N_t\kappa_t^*\dd t\big]=1-\E [N_{\tau_j}]+\delta\beta\E\big[\int_0^{\tau_j}N_t\dd t\big].$$
Using $N,\kappa^*\geq0$, \eqref{eq:f-optimal}, and the class $(D)$ property of $N$, we have that
\begin{align*}
 \E\big[\int_0^{\tau_j}|f(c_t^*,\mathcal U_t^*)|\dd t\big]
 &\leq|\beta\mathcal U_0^*| \E\big[\int_0^{\tau_j}N_t(\kappa_t^*+\delta)\dd t\big]\\
 &\leq|\mathcal U_0^*| \left(1+(1+2\delta|\beta|T)\sup_{\tau\leq T}\E [N_\tau]\right)<+\infty.
\end{align*}
By monotone convergence theorem, one finally derives \eqref{eq:fcu}. 
From \eqref{eq:fcu} and the class~$(D)$ property of $\mathcal U^*$,  it implies that the local martingale $G^{\pi^*,\kappa^*}$ is uniformly integrable. Therefore, \eqref{eq:EZutility} holds by taking conditional expectations at $T$,  and hence $c^*\in\mathcal C_a$.  We then complete the proof by the definition of  $\mathcal{A}_{D}(Y;x)$ and Proposition~\ref{pro:principle}.
\end{proof}

By solving \eqref{eq:Ndynamics} and using  $\beta\kappa_t^*=\psi g(Y_t)$, we obtain 
\begin{equation}\label{eq: N-equation}
 N_t=\exp\left(\int_0^t(\delta\beta-\psi g(Y_s))\dd s\right)L_t, \qquad
 L_t=\mathcal E\left(\int_{0}^{\cdot}q_{s} \cdot \dd B_{s}\right)_t.
\end{equation}
Here,  $\mathcal E$ denotes the stochastic exponential, and $L$ is a positive local martingale.  We refer to $-\psi g(Y_t)$ as the \textit{consumption drift} of $N$ in \eqref{eq:Ndynamics}.  Its sign determines whether the \textit{consumption factor} $e^{-\psi\int_0^t g(Y_s)\dd s}$ dampens or amplifies $L_t$ in the \textit{discounted normalized candidate utility}  $\bar N_{t}:=e^{-\delta\beta t}N_t$.   This factorization will be used to establish the class $(D)$ property of $N$.


\section{Verification by entropy and BMO estimates}\label{sec:5}

This section uses the entropy method and BMO estimates to verify the conditions of Theorem~\ref{thm:N-verify}. Table~\ref{tab:methods} summarizes these methods together with the weighted power criterion developed in Section~\ref{sec:power}.   We first review the entropy argument for Cases $(i)$ and $(ii)$. Then we develop the direct entropy method for Case $(iii)$ and explain how a BMO argument addresses the remaining difficulty in Case $(iv)$.
\begin{table}[!htbp]
\centering
\small
\setlength{\tabcolsep}{5pt}
\renewcommand{\arraystretch}{1.15}
\caption{Verification methods in unbounded non-Markovian markets}\label{tab:methods}
\vspace{0.1in}
\renewcommand{\tabularxcolumn}[1]{m{#1}}
\begin{tabularx}{0.92\linewidth}{@{}c >{\raggedright\arraybackslash}m{0.15\linewidth} >{\raggedright\arraybackslash}X >{\raggedright\arraybackslash}m{0.24\linewidth}@{}}
\toprule
\textbf{Case} & \textbf{Parameters} & \textbf{Previous methods / obstacles} & \textbf{Our approach}\\
\midrule
$(i)$ & $\gamma>1$\newline $\psi>1$\newline $\beta<0$
 &  Entropy of $L$ \citep{HLT26, FTZ26}\newline
   $r$ bounded below\newline
   $\Rightarrow Y$ bounded above\newline
   $\Rightarrow -g(Y)$ bounded above\newline
   $\Rightarrow N$ of class $(D)$
 & Weighted power:Th.\ref{thm:power1}\\
\midrule
$(ii)$ & $0<\gamma<1$\newline $\psi>1$\newline $\beta>0$
 & Entropy of $L$ \citep{HLT26}\newline
   $g>0$ and $L$ a uniformly integrable martingale\newline
   $\Rightarrow N$ of class $(D)$
 & Weighted power:Th.~\ref{th:main}\\
\midrule
$(iii)$ & $\gamma>1$\newline $0<\psi<1$\newline $\beta>0$
 & Entropy of $L$ not established
 & Direct entropy: Th.~\ref{thm:entropy}\newline
  Weighted power:Th.~\ref{th:main}\\
\midrule
$(iv)$ & $0<\gamma<1$\newline $0<\psi<1$\newline $\beta<0$
 & Entropy of $L$ alone is insufficient\newline
   No available upper bound on $Y$ \newline to control the consumption factor
 & BMO: Cor.~\ref{cor:bmo}\newline
   Weighted power:Th.~\ref{th:main}\\
\bottomrule
\end{tabularx}
\end{table}


In non-Markovian market environments, the preceding arguments  first establish the uniform integrability of local martingale $L$ defined in \eqref{eq: N-equation}. For bounded market coefficients, \cite{MX18} established a verification theorem using the boundedness of $Y$ and the BMO property of $\int_0^\cdot Z_s\cdot\dd B_s$, under the conditions  $\psi>1$ with $\gamma\psi\geq1$ and $\psi<1$ with $\gamma\psi\leq1$. For Case $(i)$, Theorem 3.1 of  \cite{FTZ26} relied on relative entropy of $L$ under unbounded market coefficients. Chapter 7 of \cite{HLT26} addressed both Cases $(i)$ and $(ii)$ via relative entropy for unbounded market coefficients with $r=0$. For a suitable localizing sequence of stopping times
$\tau_j\uparrow T$,  It\^o’s formula yields
\begin{equation}\label{eq:Lentropy}
\mathbb{E}[L_{\tau_j}\log L_{\tau_j}]=\frac{1}{2}\mathbb{E}\big[\int_0^{\tau_j}L_t|q_t|^2\dd t \big].
\end{equation}
For Cases $(i)$ and $(ii)$, the entropy arguments in the cited works use BSDE to control the right-hand side of \eqref{eq:Lentropy} uniformly in $j$.  Then uniform integrability of $L$  follows from the de la Vall\'ee Poussin  criterion.
 The remaining steps proceed  as follows.  In Case $(i)$, the upper bound for $Y$ provides an upper bound for $-g(Y)$, so the uniform integrability of the martingale $L$ implies that $N$ is of class $(D)$ by \eqref{eq: N-equation}.   In Case $(ii)$, the condition $g>0$ implies that $N$ is of class $(D)$ if $L$ is a uniformly integrable martingale.  

In Case $(iii)$, $g>0$ still permits the argument from $L$ to $N$. However, when we estimate \eqref{eq:Lentropy} by $LY$, it  yields $\mathbb{E}[\int_0^{\tau_{j}} L_tg(Y_t)\dd t]$,  a term that cannot be controlled using the available upper bound for $Y$.  In Case $(iv)$, $g<0$, so the consumption factor in \eqref{eq: N-equation}  amplifies $L$. The uniform integrability of $L$ alone does not transfer to $N$.  Corollary~\ref{cor:bmo}  provides a bounded $Y$ and a uniformly integrable $L$ under a conditional exponential moment assumption.


A closer look at \eqref{eq: N-equation}  reveals a favorable effect in Case $(iii)$. Since $g>0$ in Case $(iii)$, the consumption factor dampens $L$.  To exploit this effect, we keep the consumption drift and estimate $\bar N$ directly.  By applying It\^o's formula to $\bar N Y$, this yields the combined consumption term $g(Y)(1+\psi Y)$, which is bounded above by the property of $g$. The following theorem leverages this structure to study the class (D) property of $N$ via an entropy estimate, allowing $r$ to be unbounded below.
\begin{theorem}\label{thm:entropy}
Suppose $\gamma>1$ and $0<\psi<1$. Let $(Y,Z)$ be a solution of \eqref{eq:mainbsde} with $Y$ continuous and $\int_0^T|Z_t|^2\dd t<+\infty$ almost surely. Set $Y_*^+=\sup_{t\leq T}Y_t^+$. If
\begin{equation}\label{eq:entmoment}
 \E\Big[e^{p\big(Y_*^++(\gamma-1)\int_0^T r_t^-\dd t\big)}\Big]<+\infty
 \qquad\text{for some }p>1,
\end{equation}
then $N$ is of class $(D)$. Consequently, by Theorem~\ref{thm:N-verify}, $(\pi^*,\kappa^*)\in\mathcal A_D(Y;x)$ and is optimal. 

In particular, if \eqref{eq:bsdemoment} holds for some $k>\max\{2,C_{\mathrm{ez}}\}$, then the solution constructed in Proposition~\ref{pro:bsdeexist} satisfies \eqref{eq:entmoment}.
\end{theorem}

\begin{proof}
It suffices to show that $\bar N$ is of class $(D)$, since $N_t=e^{\delta\beta t}\bar N_t$. By \eqref{eq:Ndynamics}, we have
\begin{equation*}
 \frac{\dd\bar N_t}{\bar N_t}=-\psi g(Y_t)\dd t+q_t\cdot\dd B_t, \qquad \bar N_0=1.
\end{equation*}
Since $g\geq0$, $\bar N$ is a nonnegative supermartingale and $\E[\bar N_\tau]\leq1$ for any stopping time $\tau\leq T$.

Applying It\^o's formula to $\bar N Y$, one gets
\begin{align}\label{eq:barNY}
 \dd(\bar N_tY_t)=\bar N_t\left[q_t\cdot Z_t-h(t,Z_t)-g(Y_t)(1+\psi Y_t)\right]\dd t+\bar N_t(Z_t+Y_tq_t)\cdot\dd B_t.
\end{align}We estimate the two terms in the drift separately. For the quadratic term $h$, since $\gamma>1$ and $\beta>0$, by \eqref{eq:h-generator}, we have  $$h(t,z)\leq \frac{|z|^2}{2}+(\gamma-1)r_t^-.$$ 
Moreover,  from \eqref{eq:h-M} and \eqref{eq:q},  we have $q_t=\nabla_z h(t,Z_t)$. Hence, by the convexity of $h(t,\cdot)$ and Fenchel duality,  one derives
\begin{align*}
 q_t\cdot Z_t-h(t,Z_t)&=\sup_{z\in\mathbb R^d}\{q_t\cdot z-h(t,z)\}\\
 &\geq\sup_{z\in\mathbb R^d}\left\{q_t\cdot z-\frac{1}{2}|z|^2\right\}-(\gamma-1)r_t^-=\frac{1}{2}|q_t|^2-(\gamma-1)r_t^-,
\end{align*}where the last supremum is attained at $z=q_t$. The combined consumption term  $g(y)(1+\psi y)$ has the maximum value at $y=(\beta-1)/\psi$.  Thus,
$$g(y)(1+\psi y)\leq\beta g\left(\frac{\beta-1}{\psi}\right)=\beta e^{1/\beta-1}g(0),\qquad y\in\mathbb R.$$

Choose suitable stopping times $\tau_j\uparrow T$ for \eqref{eq:barNY} such that the stopped stochastic integrals are true martingales and the drift terms are integrable.  For any stopping time $\tau\leq T$, set $\rho=\tau\wedge\tau_j$. Using the above two inequalities  and taking expectations on both sides of \eqref{eq:barNY},  one  can get
\begin{align}\label{eq:Nq2}
 \frac{1}{2}\E\big[\int_0^\rho\bar N_t|q_t|^2\dd t\big]\leq -Y_0+T\beta e^{1/\beta-1}g(0)+\E[\bar N_\rho Y_\rho] +(\gamma-1)\E\big[\int_0^\rho\bar N_t r_t^-\dd t\big],
\end{align}where we use $\E[\int_0^\rho\bar N_t\dd t]\leq T$.

Define
\begin{equation}\label{eq:M}
 M_t=\bar N_t+\psi\int_0^t\bar N_sg(Y_s)\dd s=1+\int_0^t\bar N_sq_s\cdot\dd B_s,\quad t\in[0,T].
\end{equation}
Then $M$ is a positive local martingale with $M_0=1$ and $\bar N\leq M$. 

Set $l(x)=x\log(1+x)$ for $x>0$. By the de la Vall\'ee Poussin criterion, it suffices to prove \begin{align}\label{eq:l(M)}
\sup_{\tau\leq T}\E[l(M_\tau)]<+\infty.
\end{align}
Then, one can obtain the class $(D)$ property of $\bar N$, and hence of $N$.

We redefine the localizing sequence $\tau'_j$  by $\tau_j\wedge\inf\{t\geq0: M_t \geq j\}\wedge T$, then $(M_{t\wedge\tau'_j})_{t\in[0,T]}$ is a bounded martingale. For convenience,  we  denote $\rho=\tau\wedge\tau'_j$ for the refined sequence. By the martingale property of $M^\rho$ and Tonelli's theorem, one has
\begin{align}\label{eq:Nr}
 \E\big[\int_0^\rho\bar N_t r_t^-\dd t\big] &\le\E\big[\int_0^\rho M_t r_t^-\dd t\big]=\E\Big[M_\rho\int_0^\rho r_t^-\dd t\Big].
\end{align}The derivatives of $l$ satisfy
$$l'(x)=\log(1+x)+\frac{x}{1+x}>0,\qquad l''(x)=\frac{2+x}{(1+x)^2}\leq\frac{1}{x}.$$
In particular, we have 
\begin{align}\label{eq:lmn}
l''(M_t)\bar N_t^2\leq \frac{\bar N_t^2}{M_t}\leq\bar N_t. 
\end{align}
Applying It\^o's formula to $l(M)$, and using \eqref{eq:lmn}, \eqref{eq:Nq2}, \eqref{eq:Nr} and $\bar N_\rho Y_\rho\leq M_\rho Y_*^+$,   we obtain
\begin{align}\label{eq:lm-bound}
 \E[l(M_\rho)]&=\log2+\frac12\E\big[\int_0^\rho l''(M_t)\bar N_t^2|q_t|^2\dd t\big]\nonumber\\
 &\leq\log2+\frac12\E\big[\int_0^\rho\bar N_t|q_t|^2\dd t\big]\nonumber\\
 &\leq\log2-Y_0+T\beta e^{1/\beta-1}g(0)+\E\left[M_\rho\Big(Y_*^++(\gamma-1)\int_0^T r_t^-\dd t\Big)\right].
\end{align}By Young's inequality, one gets
$$xy\leq\frac{1}{\epsilon} l(x)+\frac{1}{\epsilon} e^{\epsilon y},\qquad x\geq0,\quad y\geq0, \quad \epsilon>0.$$Applying this inequality to \eqref{eq:lm-bound},  from \eqref{eq:entmoment}, one derives that
\begin{align*}
 \left(1-\frac1p\right)\E[l(M_\rho)]\leq\log2-Y_0+T\beta e^{1/\beta-1}g(0)+\frac{1}{p}\E\Big[e^{p\big(Y_*^++(\gamma-1)\int_0^T r_t^-\dd t\big)}\Big]<+\infty.
\end{align*}
This bound is uniform in $\tau$ and $j$. Letting $j\to+\infty$ and applying Fatou's lemma, one finally gets that \eqref{eq:l(M)} holds.
Hence, $N$ is of class $(D)$, and the admissibility and optimality claims follow from Theorem~\ref{thm:N-verify}.

For the last assertion, observe that
$$a_{1t}=\big((1-\gamma)r_t+g(0)-\delta\beta\big)^+,\qquad (\gamma-1)r_t^-\leq a_{1t}+|g(0)-\delta\beta|.$$Then, we have
$$Y_*^++(\gamma-1)\int_0^T r_t^-\,\mathrm dt\leq Y_*+\int_0^Ta_t \dd t +T|g(0)-\delta\beta|.$$
Taking $p=k/2>1$, by the preceding estimate and Cauchy-Schwarz inequality, one obtains
\begin{align*}
 \E\Big[e^{p\big(Y_*^++(\gamma-1)\int_0^T r_t^-\dd t\big)}\Big]\leq e^{pT|g(0)-\delta\beta|}
 \left(\E[e^{kY_*}]\right)^{1/2}
 \left(\E\Big[e^{k\int_0^Ta_t\dd t}\Big]\right)^{1/2}.\end{align*}
The right-hand side is finite by \eqref{eq:bsdeclass} and \eqref{eq:bsdemoment}, so \eqref{eq:entmoment} holds.
\end{proof}

In Case $(iv)$, $g<0$, so the adjustment term in \eqref{eq:M} is nonpositive,  and the domination $\bar N\leq M$ required for the entropy argument fails to hold. The following corollary provides a market condition ensuring that $Y$ is bounded and $L$ is a uniformly integrable martingale. Together with \eqref{eq: N-equation}, these properties imply that $N$ belongs to class $(D)$.

\begin{corollary}\label{cor:bmo}
Suppose $0<\gamma<1$ and $0<\psi<1$. Suppose there exists 
$k>C_{\mathrm{ez}}$ such that
\begin{equation}\label{eq:condexp}
 \sup_{\tau\leq T}\left\|\E\left[e^{k\int_\tau^T m_s\dd s} \mid\mathscr{F}_\tau\right]\right\|_\infty<+\infty.
\end{equation}Then the solution constructed in Proposition~\ref{pro:bsdeexist} satisfies $Y_*\in L^\infty$,  and the associated feedback strategy is admissible and optimal.
\end{corollary}

\begin{proof} 
Taking $\tau=0$ in \eqref{eq:condexp}, it implies $\E[e^{k\int_0^T m_s\dd s}]<+\infty$. Thus, by Proposition~\ref{pro:bsdeexist}, BSDE \eqref{eq:mainbsde}  admits a solution with $\E[\int_0^T |Z_s|^2\dd s]<+\infty$. Since $a_t\leq|g(0)-\delta\beta|+m_t$ and $k>C_{\mathrm{ez}}$, by conditional Jensen's inequality and \eqref{eq:Y-bounds},  it yields that $$ |Y_t|\leq T|g(0)-\delta\beta|+\frac{1}{k}\log\E\left[e^{k\int_t^T m_s\dd s}\mid\mathscr{F}_t\right].$$ By condition \eqref{eq:condexp}, we then can get $Y_*\in L^\infty$, and hence $g(Y)$ is bounded.

Since $\gamma<1$ and $\beta<0$,   by  \eqref{eq:h-generator}, we then can get  $$\mathcal H(t,Y_t,Z_t) \geq \frac{1}{2}|Z_t|^2-(1-\gamma)r_t^- -\|g(Y)\|_\infty.$$ 
Taking conditional expectations at any stopping time $\tau\leq T$ and using $Y_T=0$, we get
\begin{align*}
 \frac{1}{2}\E\left[\int_\tau^T|Z_s|^2\dd s\mid\mathscr{F}_\tau\right]&\leq Y_\tau+T\|g(Y)\|_\infty+(1-\gamma)\E\left[\int_\tau^T r_s^-\dd s\mid\mathscr{F}_\tau\right].
\end{align*}
The last term is uniformly bounded because $(1-\gamma)r_t^-\leq m_t$ and
\begin{align}\label{eq:m-BMO}
 \E\left[\int_\tau^T m_s\dd s\mid\mathscr{F}_\tau\right]\leq\frac{1}{k}\log\E\left[e^{k\int_\tau^T m_s\dd s}\mid\mathscr{F}_\tau\right].\end{align}
By \eqref{eq:condexp}, the right-hand side of \eqref{eq:m-BMO} is uniformly bounded. From the definition of $m_{t}$ in \eqref{eq:m-a-bound}, one gets $m_t\geq(1-\gamma)|\theta_t|^2/\gamma$. Hence, 
\begin{align*}
\E\left[\int_\tau^T|\theta_s|^2\dd s\mid\mathscr F_\tau\right]&\leq\frac{\gamma}{1-\gamma}\E\left[\int_\tau^T m_s\dd s\mid\mathscr F_\tau\right]\\&\leq\frac{\gamma}{k(1-\gamma)}\log\E\left[e^{k\int_\tau^T m_s\dd s}\mid\mathscr F_\tau\right].
\end{align*}
Therefore, $\int_0^\cdot Z_s\cdot\dd B_s$ and $\int_0^\cdot \theta_s\cdot\dd B_s$ are both BMO martingales. By \eqref{eq:q}, $\int_0^\cdot q_s\cdot\dd B_s$ is a BMO martingale as well,  and thereby $L$ is a uniformly integrable martingale by \cite{K94}. 

Finally,  the equation \eqref{eq: N-equation} implies that $$N_t\leq e^{\psi T\|g(Y)\|_\infty}L_t,$$ so $N$ is of class $(D)$. Since $\beta<0$,  one can get the admissibility and optimality of $(\pi^{*}, \kappa^{*})$ by Theorem~\ref{thm:N-verify}.
\end{proof}
     
Condition \eqref{eq:condexp} holds, for example, when $\int_0^T(|r_t|+|\theta_t|^2)\dd t$ is essentially bounded. The next section provides a verification criterion for all four cases using unconditional exponential moments.
     

\section{Verification by weighted power estimates}\label{sec:power}

We now verify the conditions of Theorem~\ref{thm:N-verify} by weighted power estimates. The aim is to show that
$$\sup_{\tau\leq T}\E[N_\tau^{1+\varepsilon}]<+\infty \qquad\text{for some }\varepsilon>0,$$which implies that $N$ is of class $(D)$. 

We first consider Cases $(ii)$--$(iv)$ in subsection~\ref{subsec:6.1}, using a weight on $N$ and allowing $r$ to be unbounded on both sides. Subsection~\ref{subsec:6.2} solves Case $(i)$, where we assign weights to $L$ and use a lower bound on $r$ to recover $N$. Both results hold under exponential moment conditions on the integrated market coefficients.

\subsection{Cases $(ii)$--$(iv)$}\label{subsec:6.1}

The key idea is as follows. To control $N$ in the presence of unbounded $Y$, we set $K=Ne^{-\alpha Y}$ and choose a suitable $\alpha$. This parameter is selected so that the consumption drift of $K$ is nonpositive,  while the quadratic term in $Z$ has a strictly negative coefficient. For $p>1$ sufficiently close to $1$,  this negative quadratic term dominates the extra quadratic term arising from It\^o's formula to $K^p$. Via exponential discounting, it  cancels the remaining drift bound, which implies a nonnegative supermartingale.  By this supermartingale property, one gets a finite expectation of the discounted $K^p$.  Using the exponential moments of the integrated market coefficients, we apply H\"older's inequality to eliminate the discount factor and control a lower-order moment of $K$.   Furthermore, using an exponential moment of $Y_*$, we remove the weight in $N=Ke^{\alpha Y}$ and obtain a moment of $N$ of order greater than one.

The following theorem establishes existence for the characterizing BSDE and verifies the admissibility and optimality of the feedback strategy in Cases $(ii)$-$(iv)$.

\begin{theorem}\label{th:main}
Suppose $(\gamma,\psi)$ belongs to Cases $(ii)$--$(iv)$.
Then there exist constants $\varepsilon_0>0$ and $k_0>C_{\mathrm{ez}}$,
depending only on the preference parameters and $T$, with the
following property. If the market coefficients satisfy
\begin{equation}\label{eq:marketparameter}
 \mathbb E\left[e^{kC_{\mathrm{ez}}\int_0^T
 (|r_t|+|\theta_t|^2)\dd t}\right]<+\infty
\end{equation}
for some $k\geq k_0$, then the following conclusions hold.
\begin{enumerate}
\item[$(a)$] The BSDE \eqref{eq:mainbsde} admits a solution $(Y,Z)$ with continuous $Y$ and
\begin{equation}\label{eq:solutionclass}
 \mathbb E[e^{kY_*}]<+\infty,\qquad \mathbb E\big[\int_0^T|Z_t|^2\,\mathrm dt\big]<+\infty.
\end{equation}
\item[$(b)$] For any solution $(Y,Z)$ of BSDE \eqref{eq:mainbsde} satisfying \eqref{eq:solutionclass}, the associated process $N$ satisfies
$$\sup_{\tau\leq T}\mathbb E[N_\tau^{1+4\varepsilon_0}]<+\infty.$$
Thus,  $N$ is of class $(D)$. By Theorem~\ref{thm:N-verify}, the
feedback strategy $(\pi^*,\kappa^*)$ belongs to $\mathcal A_D(Y;x)$
and attains $V(x)=u(x)e^{Y_0}$.
\end{enumerate}
\end{theorem}

Here,  we adopt a ``forward'' point of view. More precisely, we write $K$ as a solution of  the ``forward'' SDE, and then we obtain an $L^p$ estimate for $K$ when $p>1$ and $p$ close to $1$.  To prove Theorem~\ref{th:main}, we first derive a power estimate for $K=Ne^{-\alpha Y}$ and identify the exponential moments needed to recover a moment of $N$ of order greater than one.  We then choose $\varepsilon_0$ and $k_0$.  By \eqref{eq:marketparameter} and Proposition~\ref{pro:bsdeexist}, we obtain these moments and a solution in the stated class. 

Fix a solution $(Y,Z)$  of BSDE \eqref{eq:mainbsde} with continuous $Y$ and $\int_0^T|Z_t|^2\dd t<+\infty$ almost surely. We determine $\alpha$ from the drift of $K$. By It\^o's formula, \eqref{eq:Ndynamics} and \eqref{eq:q}, one derives
\begin{align}\label{eq:Kdynamics}
 \frac{\dd K_t}{K_t}=&\left[\delta\beta(1-\alpha)+\alpha(1-\gamma)r_t+\frac{\alpha(1-\gamma)}{2\gamma}|\theta_t|^2+(\alpha-\psi)g(Y_t)\right.\nonumber\\
 &\left.\hspace{10mm}-\frac\alpha2 Z_t^\top(\mathsf M_t-\alpha I_d)Z_t\right]\dd t\\
 &+\left[(\mathsf M_t-\alpha I_d)Z_t+\frac{1-\gamma}{\gamma}\theta_t\right]\cdot\dd B_t.\nonumber
\end{align}
By  \eqref{eq:Mz2}, we then have
$$Z_t^\top(\mathsf M_t-\alpha I_d)Z_t\geq(\min\{1,1/\gamma\}-\alpha)|Z_t|^2.
$$
For $0<\alpha<\min\{1,1/\gamma\}$, define
\begin{align}\label{eq:lambda-alpha}
\lambda_\alpha=\frac{\alpha}{2}\left(\min\{1,1/\gamma\}-\alpha\right)>0.
 \end{align}
The quadratic term in \eqref{eq:Kdynamics} is thus bounded above by $-\lambda_\alpha|Z_t|^2$. To make the consumption drift  $(\alpha-\psi)g(Y_t)$ of $K$ nonpositive, we further take $\alpha<\psi$ in Cases $(ii)$ and $(iii)$, where $g>0$. In Case $(iv)$, where $g<0$, we choose $\alpha=\psi$, which eliminates this term and satisfies $\alpha<\min\{1,1/\gamma\}=1$ since $\psi<1$.  We therefore choose
\begin{equation}\label{eq:alpha}
 \alpha=
\begin{cases}
 \frac12\min\{\psi,1,1/\gamma\},&\text{in Cases $(ii)$ and $(iii)$},\\
 \psi,&\text{in Case $(iv)$}.
 \end{cases}
\end{equation}

With this choice of $\alpha$, rewrite \eqref{eq:Kdynamics} as $$ \frac{\dd K_t}{K_t}=a_t^K\dd t+v_t^K\cdot\dd B_t,$$where $a^K$ and $v^K$ are the drift and diffusion coefficients  of $\dd K/K$ respectively.   Since $\mathsf M_t$ is symmetric with eigenvalues in $[\min\{1,1/\gamma\},\max\{1,1/\gamma\}]$ and $\alpha<\min\{1,1/\gamma\}$, we have
$$\|\mathsf M_t-\alpha I_d\|=\max_{\substack{\text {all eigenvalues~} \lambda \\ \text{ of~}  \mathsf M_t-\alpha I_d}} |\lambda| \leq\max\{1,1/\gamma\}-\alpha, $$where $\|\cdot\|$ denotes the operator norm induced by the Euclidean norm. Therefore, we get 
\begin{equation}\label{eq:K-guji}
a_t^K\leq d_\alpha(1+|r_t|+|\theta_t|^2)-\lambda_\alpha|Z_t|^2 \text{~~and~~}
|v_t^K|^2 \leq d_\alpha(|Z_t|^2+|\theta_t|^2),
\end{equation} where $\lambda_\alpha$ is defined in \eqref{eq:lambda-alpha}, and $d_\alpha$ is chosen as 
\begin{align*}
 d_\alpha= \max\left\{\delta|\beta|(1-\alpha), \alpha|1-\gamma|, \frac{\alpha(1-\gamma)^+}{2\gamma}, 2\left(\max\Big\{1,\frac{1}{\gamma}\Big\}-\alpha\right)^2, \frac{2(1-\gamma)^2}{\gamma^2}\right\}.
\end{align*}

To obtain a power moment of $K$, applying It\^o's formula to $K^p$ for $p>1$, one gets
\begin{align}\label{eq:KPdynamics}
 \dd K_t^p=pK_t^p\left(a_t^K+\frac{p-1}{2}|v_t^K|^2\right)\dd t +pK_t^pv_t^K\cdot\dd B_t.
\end{align}
By \eqref{eq:K-guji}, it implies
\begin{align*}
p\big(a_t^K+\frac{p-1}{2}|v_t^K|^2\big)\leq d_\alpha p\left(1+\frac{p-1}{2}\right)(1+|r_t|+|\theta_t|^2)-p\left(\lambda_\alpha-\frac{p-1}{2}d_\alpha\right)|Z_t|^2.
\end{align*}
Choosing $p>1$ sufficiently close to one, we can make the coefficient of $|Z|^2$ nonpositive. We can then remove the remaining drift bound by exponential discounting. 

The lemma below first establishes the resulting supermartingale estimate and then applies H\"older's  inequality to derive the moments of $K$ and $N$.

\begin{lemma}\label{lem:power}
For $K=Ne^{-\alpha Y}$ defined above, fix $1<p<1+2\lambda_\alpha/d_\alpha$ and set $d_{\alpha,p}=p(p+1)d_\alpha/2$. Then $e^{-d_{\alpha,p}\Lambda}K^p$ is a nonnegative supermartingale. 

Moreover, if $\E[e^{qd_{\alpha,p}\Lambda_T/(p-q)}]<+\infty$ for some $q\in(1,p)$, then
\begin{equation}\label{eq:Kmoment}
 \sup_{\tau\leq T}\E[K_\tau^q]<+\infty.
\end{equation}
In addition, if $\E[e^{\alpha sqY_* /(q-s)}]<+\infty$ for some $s\in(1,q)$, then
\begin{equation}\label{eq:Nmoment}
 \sup_{\tau\leq T}\E[N_\tau^s]<+\infty.
\end{equation}
In particular, $N$ is of class $(D)$. 
\end{lemma}
\begin{proof}
Coming back to the equation \eqref{eq:KPdynamics},  noting $\Lambda_t=\int_0^t(1+|r_s|+|\theta_s|^2)\dd s$,  by It\^o's formula, one gets 
\begin{align*}
 \dd\left(e^{-d_{\alpha,p}\Lambda_t}K_t^p\right)={}&e^{-d_{\alpha,p}\Lambda_t}K_t^p\left[p a_t^K+\frac{p(p-1)}2|v_t^K|^2-d_{\alpha,p}(1+|r_t|+|\theta_t|^2)\right]\dd t\\
 &+p e^{-d_{\alpha,p}\Lambda_t}K_t^pv_t^K\cdot\dd B_t.
\end{align*}
By the preceding drift estimate and the choice of $p$, the expression in brackets is at most
$$-p\left(\lambda_\alpha-\frac{p-1}{2}d_\alpha\right)|Z_t|^2\leq0.$$
Therefore,  $e^{-d_{\alpha,p}\Lambda}K^p$ is a nonnegative local supermartingale, and hence a supermartingale.   In particular, for every stopping time $\tau\leq T$,
$$\E\left[e^{-d_{\alpha,p}\Lambda_\tau}K_\tau^p\right]\leq K_0^p.$$
 
For $1<q<p$, by H\"older's inequality, one gets 
\begin{align}\label{eq:Kqcase2-4}
 \E[K_\tau^q]=\E\left[ \left(e^{-d_{\alpha,p}\Lambda_\tau}K_\tau^p\right)^{q/p}e^{d_{\alpha,p}q\Lambda_\tau/p}\right]\leq K_0^q \left(\E\left[e^{\frac{d_{\alpha,p}q}{p-q}\Lambda_T}\right]\right)^{(p-q)/p}.
\end{align}By the condition on the exponential moment of $\Lambda_T$, one gets  \eqref{eq:Kmoment}.

Since $N=Ke^{\alpha Y}$, for $1<s<q$, using H\"older's inequality again, one obtains
$$\E[N_\tau^s]=\E[K^{s}_{\tau}e^{s\alpha Y_{\tau}}]\leq\left(\E[K_\tau^q]\right)^{s/q}\left(\E\left[e^{\frac{\alpha sq}{q-s}Y_*}\right]\right)^{(q-s)/q}<+\infty.
$$The right-hand side is uniformly bounded over all stopping times $\tau\leq T$ by \eqref{eq:Kmoment}. Hence, \eqref{eq:Nmoment} holds, and thereby $N$ is of class $(D)$.
\end{proof}

Lemma~\ref{lem:power} reduces verification to exponential moments of $\Lambda_T$ and $Y_*$. We now choose the suitable power orders so that \eqref{eq:marketparameter} and Proposition~\ref{pro:bsdeexist} ensure these moments.


\indent\textbf{Proof of Theorem~\ref{th:main}}. 
Choose $\alpha$ as in \eqref{eq:alpha} and fix $0<\varepsilon_0<\lambda_\alpha/(4d_\alpha)$. In Lemma~\ref{lem:power}, we can set
$$p=1+8\varepsilon_0,\qquad q=1+6\varepsilon_0,\qquad s=1+4\varepsilon_0.
$$Then $1<s<q<p<1+2\lambda_\alpha/d_\alpha$. Denote $d_{\alpha,\varepsilon_0}=d_{\alpha,p}=(1+8\varepsilon_0)(1+4\varepsilon_0)d_\alpha$.

We now choose $k_0$ to meet the moment requirements of Lemma~\ref{lem:power}.  Since $$m_t\leq C_{\mathrm{ez}}(|r_t|+|\theta_t|^2),$$ the market condition \eqref{eq:marketparameter} and Proposition~\ref{pro:bsdeexist} provide a solution satisfying \eqref{eq:solutionclass} whenever $k>C_{\mathrm{ez}}$. On the other hand,  by the fact that $\Lambda_T=T+\int_0^T(|r_t|+|\theta_t|^2)\dd t$,  \eqref{eq:marketparameter}  is equivalent to $\E[e^{kC_{\mathrm{ez}}\Lambda_T}]<+\infty$. Thus, the moment requirements for \eqref{eq:Kmoment} and \eqref{eq:Nmoment} are satisfied provided that
$$k>\frac{\alpha sq}{q-s},\qquad  kC_{\mathrm{ez}}>\frac{qd_{\alpha,p}}{p-q}.
$$

Consequently, substituting the chosen values of $p,q,s$, we choose
\begin{equation}\label{eq:powerthreshold}
 k_0>\max\left\{C_{\mathrm{ez}}, \frac{\alpha(1+4\varepsilon_0)(1+6\varepsilon_0)}{2\varepsilon_0},
 \frac{d_{\alpha,\varepsilon_0}(1+6\varepsilon_0)}{2\varepsilon_0 C_{\mathrm{ez}}} \right\}.
\end{equation}These constants depend only on the preference parameters and $T$.
For every $k\geq k_0$ satisfying \eqref{eq:marketparameter},  the claim $(a)$ holds by Proposition~\ref{pro:bsdeexist}.  For any solution in the stated class, $k\geq k_{0}$ satisfies  all the required moments in Lemma~\ref{lem:power}. Hence, 
$$\sup_{\tau\leq T}\E[N_\tau^{1+4\varepsilon_0}]<+\infty.$$
By Theorem~\ref{thm:N-verify}, we complete the proof.  \hfill$\Box$

\subsection{Case $(i)$}\label{subsec:6.2}

In Case $(i)$, $\gamma>1$, $\psi>1$ and $g<0$.  For $0<\alpha<1/\gamma$, the consumption drift
$(\alpha-\psi)g(Y)$ of $Ne^{-\alpha Y}$ in \eqref{eq:Kdynamics}
is positive. We therefore use $K=Le^{-\alpha Y}$, whose consumption
drift is $\alpha g(Y)\leq0$.  A lower bound on $r$ will imply an upper bound on $Y$,  which allows us to recover a power moment of $N$ directly from that of $K$.

\begin{theorem}\label{thm:power1}
Suppose $\gamma>1$, $\psi>1$ and
\begin{equation}\label{eq:rlower}
 r_t\geq-\underline r\qquad\dd t\otimes\dd\mathbb P\text{-a.e.}
\end{equation}
for a deterministic $\underline r\geq0$. Fix $k>C_{\mathrm{ez}}$. 
Then there exist constants $\varepsilon_0>0$ depending only on
the preference parameters, and $p_0>0$ depending only on the
preference parameters and $k$, with the following property.
If the market coefficients satisfy
\begin{equation}\label{eq:power1market}
 \mathbb E\left[e^{p\int_0^T(|r_t|+|\theta_t|^2)\dd t}\right]
 <+\infty
\end{equation}
for some $p>p_0$, then the following conclusions hold.
\begin{enumerate}
\item[$(a)$] The BSDE \eqref{eq:mainbsde} admits a solution $(Y,Z)$ with continuous $Y$ satisfying \eqref{eq:solutionclass}.
\item[$(b)$] For any solution $(Y,Z)$ in this class, the associated process $N$ satisfies
$$ \sup_{\tau\leq T}\E[N_\tau^{1+6\varepsilon_0}]<+\infty.$$
Thus $N$ is of class $(D)$. Consequently, the feedback strategy $(\pi^*,\kappa^*)$ belongs to $\mathcal A_D(Y;x)$ and attains $V(x)=u(x)e^{Y_0}$.
\end{enumerate}
\end{theorem}

\begin{proof}
We first derive an estimate for any solution in the stated class, and then verify existence under \eqref{eq:power1market}. Fix such a solution $(Y,Z)$.  Since $\gamma>1$, $g<0$ and $r\geq-\underline r$, by \eqref{eq:h-generator}, we have that $$ \mathcal H(t,y,z)=h(t,z)+g(y)\leq\frac12|z|^2+\zeta,$$where  $\zeta=(\gamma-1)\underline r-\delta\beta>0.$ By It\^o's formula, $e^{Y_t+\zeta t}$ is a local submartingale. Since $k>C_{\mathrm{ez}}\geq1$, we have $e^{Y_*+\zeta T}$ is integrable. By removing localization and taking conditional expectations at $T$, one derives
\begin{equation}\label{eq:Yupper}
 Y_t\leq\zeta(T-t)\leq\zeta T.
\end{equation}Since $g$ is decreasing, we have that $0<-g(Y_t)\leq-g(\zeta T)$.

Set $K=Le^{-\alpha Y}$ with $\alpha=1/(2\gamma)$. By \eqref{eq: N-equation} and \eqref{eq:Yupper}, we have
\begin{equation}\label{eq:power1dom}
 N_t=K_t e^{\alpha Y_t+\int_0^t(\delta\beta-\psi g(Y_s))\dd s} \leq e^{\alpha\zeta T-\psi T g(\zeta T)}K_t.
\end{equation}
Thus it suffices to establish the corresponding power moment of $K$.

Applying It\^o's formula to $K$, we obtain $\dd K_t/K_t=a_t^K\dd t+v_t^K\cdot\dd B_t$, where
\begin{align*}
 a_t^K={}&-\alpha\delta\beta+\alpha(1-\gamma)r_t
 +\frac{\alpha(1-\gamma)}{2\gamma}|\theta_t|^2+\alpha g(Y_t)\\
 &-\frac\alpha2 Z_t^\top(\mathsf M_t-\alpha I_d)Z_t,\\
 v_t^K={}&(\mathsf M_t-\alpha I_d)Z_t +\frac{1-\gamma}{\gamma}\theta_t.
\end{align*}
Since $\alpha g(Y)\leq0$ and $\alpha<1/2$, the bounds \eqref{eq:K-guji} hold with the same expression for $d_\alpha$ and $\lambda_\alpha=1/(8\gamma^2)$.  The proof of \eqref{eq:Kmoment} in Lemma~\ref{lem:power} uses only these coefficient estimates and the finite value $K_0=e^{-\alpha Y_0}$, so it applies to the present process $K$ as well.

Choose $0<\varepsilon_0<\lambda_\alpha/(4d_\alpha)$ and use power orders $1<1+6\varepsilon_0<1+8\varepsilon_0$ in \eqref{eq:Kqcase2-4}. Set $$d_{\alpha,\varepsilon_0}=(1+8\varepsilon_0)(1+4\varepsilon_0)d_\alpha.$$ The required exponential moment is $$ \E\left[e^{\frac{d_{\alpha,\varepsilon_0}(1+6\varepsilon_0)} {2\varepsilon_0}\Lambda_T}\right]<+\infty.$$ For existence, note that $m_t\leq(\gamma-1)(|r_t|+|\theta_t|^2)$ in Case $(i)$. If $$\E\left[e^{k(\gamma-1)\int_0^T(|r_t|+|\theta_t|^2)\dd t}\right]<+\infty,$$then Proposition~\ref{pro:bsdeexist}  holds at order $k$.

Since $\Lambda_T=T+\int_0^T(|r_t|+|\theta_t|^2)\dd t$, both moment requirements follow from \eqref{eq:power1market} by choosing
\begin{equation}\label{eq:power1threshold}
 p_0=\max\left\{k(\gamma-1), \frac{d_{\alpha,\varepsilon_0}(1+6\varepsilon_0)}{2\varepsilon_0} \right\}.
\end{equation}

The claim $(a)$ is from Proposition~\ref{pro:bsdeexist}.  For every solution in this class, by \eqref{eq:Kmoment} and \eqref{eq:power1dom}, one finally  gets 
\begin{align*}
 \sup_{\tau\leq T}\E[N_\tau^{1+6\varepsilon_0}]
 &\leq e^{(1+6\varepsilon_0)(\alpha\zeta T-\psi T g(\zeta T))}
       \sup_{\tau\leq T}\E[K_\tau^{1+6\varepsilon_0}]<+\infty.
\end{align*}
The proof is complete by Theorem~\ref{thm:N-verify}.
\end{proof}

\begin{remark}
Theorems~\ref{th:main} and~\ref{thm:power1} rely on the same weighted power estimate, albeit with different weights and different assumptions
on the risk-free rate $r$. For the integrated market coefficients $\int_0^T(|r_t|+|\theta_t|^2)\dd t$, an exponential moment of order at least $k_0C_{\mathrm{ez}}$ suffices in Theorem~\ref{th:main}, and an order strictly greater than $p_0$ suffices in Theorem~\ref{thm:power1}.

In Case $(iii)$,  the weighted power estimates may require a higher-order market moment than the direct entropy criterion, though only one sufficiently large finite order is required.  Section~\ref{sec:examples} investigates this distinction in a stochastic-volatility model with a bounded range of admissible exponential moments.
\end{remark}

\subsection{Uniqueness of the characterizing BSDE}\label{subsec:uniqueness}



Unlike the classical uniqueness proofs based on direct estimates of the difference between BSDE solutions, \cite{DHR11} used the control representation to establish the uniqueness for a class of convex BSDEs.  Inspired by this route, uniqueness of the characterizing BSDE has been studied in Cases~$(i)$ or~$(ii)$ by \cite{HLT26} and \cite{FTZ26}.  Here, we provide an alternative argument that uses the preceding power estimates and the underlying consumption and investment problem.   Although this argument requires stronger exponential integrability, it is of independent interest, as it establishes BSDE uniqueness via the mutual admissibility of the feedback strategies and the martingale optimality principle.


\begin{theorem}\label{uniqueness}
Assume that one of the following conditions holds.
\begin{enumerate}
\item[$(a)$] Cases $(ii)$--$(iv)$. Let $\varepsilon_0$ and $k_0$ be as in Theorem~\ref{th:main}. The market condition \eqref{eq:marketparameter} holds
for some
$$k\geq k_{0}  \text{~~and~~} k>\frac{2(1+4\varepsilon_0)}{4\varepsilon_0}.$$
\item[$(b)$] Case $(i)$. Let the lower bound \eqref{eq:rlower} hold.  Let $\varepsilon_0$ be as in Theorem~\ref{thm:power1}, and choose $k$ satisfying $$ k>C_{\mathrm{ez}} \text{~~and~~}  k> \frac{1+6\varepsilon_0}{6\varepsilon_0}.$$Let $p_0$ be defined by \eqref{eq:power1threshold} for this choice of $k$. Assume that the market coefficients satisfy \eqref{eq:power1market} for some $p>p_0$.
\end{enumerate}
Then the characterizing BSDE \eqref{eq:mainbsde} admits a unique solution $(Y,Z)$ in the class of solutions with continuous $Y$  satisfying \eqref{eq:solutionclass}, where $k$ is the order specified in the above conditions.
\end{theorem}
\begin{proof} 
By Theorems~\ref{th:main} and~\ref{thm:power1}, we get the existence. Let $(Y,Z)$ and $(\widetilde Y,\widetilde Z)$ be two solutions in the stated class.  Denote their feedback strategies by  $(\pi^*,\kappa^*)$ and $(\widetilde\pi^*,\widetilde\kappa^*)$, and their respective wealth processes by $X^*$ and $\widetilde X^*$. Denote the corresponding  processes associated with the two solutions by $N$ and $\widetilde N$, respectively.

By the preceding verification theorems, $(\pi^*,\kappa^*)\in\mathcal A_D(Y;x)$. 
For these fixed controls the consumption stream is the same when comparing with $\widetilde Y$, so $c^*\in\mathcal C_a$ is already verified. By the definition of $\mathcal A_D(\widetilde Y;x)$,  it remains to verify that $(X^*)^{1-\gamma}e^{\widetilde Y}$ is  of class $(D)$. In fact, by \eqref{eq:N}, we have $$(X^*)^{1-\gamma}e^{\widetilde Y}=(X^*)^{1-\gamma}e^{Y} e^{\widetilde Y-Y}=x^{1-\gamma}e^{Y_{0}}N e^{\widetilde Y-Y}.$$

By Theorems~\ref{th:main} and~\ref{thm:power1},  we have $\sup_{\tau\leq T}\E[N_\tau^q]<+\infty$, where $q=1+4\varepsilon_0$ in Cases $(ii)$--$(iv)$,  and  $q=1+6\varepsilon_0$ in Case $(i)$. Here, $\varepsilon_0$ is case-dependent.  

Choose a  sufficiently small $\varepsilon\in(0,q-1)$ such that 
$$\frac{(1+\varepsilon)q}{q-1-\varepsilon}
<\begin{cases}
 k/2,&\text{in Cases $(ii)$--$(iv)$},\\
 k,&\text{in Case $(i)$}.
 \end{cases}
$$The fraction on the left is increasing in $\varepsilon$, and it tends to
$q/(q-1)$ as $\varepsilon\downarrow0$.   A sufficiently small
$\varepsilon>0$ can be chosen whenever $k>q/(q-1)$ in Case $(i)$
or $k>2q/(q-1)$ in Cases $(ii)$-$(iv)$.  The selected $k$ in
Theorem~\ref{uniqueness} ensures these strict inequalities.

Then for every stopping time $\tau\leq T$, by H\"older's inequality, 
\begin{align*}
 \E\left[\left(N_\tau e^{\widetilde Y_\tau-Y_\tau}\right)^{1+\varepsilon}\right]
 &\leq\left(\E[N_\tau^q]\right)^{(1+\varepsilon)/q}
 \left(\E\left[e^{\frac{(1+\varepsilon)q}{q-1-\varepsilon} (\widetilde Y_\tau-Y_\tau)}\right]\right)^{(q-1-\varepsilon)/q}.
\end{align*}
In Cases $(ii)$--$(iv)$, using Cauchy-Schwarz inequality, one gets
$$\E\left[e^{\frac{(1+\varepsilon)q}{q-1-\varepsilon}(\widetilde Y_\tau-Y_\tau)}\right]\leq (\E[e^{kY_*}]\E[e^{k\widetilde Y_*}])^{1/2}.$$
In Case $(i)$, since $\widetilde Y\leq \zeta T$,  we get that  $\E[e^{\frac{(1+\varepsilon)q}{q-1-\varepsilon} (\widetilde Y_\tau-Y_\tau)}]\leq e^{k\zeta T}\E[e^{kY_*^-}]$.   These bounds are uniform over stopping times, so
 $(X^*)^{1-\gamma}e^{\widetilde Y}$ is of class $(D)$, and hence,  $(\pi^*,\kappa^*)\in\mathcal A_D(\widetilde Y;x)$.  

From Proposition~\ref{pro:principle}, we know that for every $(\widetilde\pi,\widetilde\kappa)\in\mathcal A_D(\widetilde Y;x)$,  $$U_t^{\widetilde\pi,\widetilde\kappa} \leq \mathcal{U}_t^{\widetilde\pi,\widetilde\kappa}=u(X_t^{\widetilde\pi,\widetilde\kappa})e^{\widetilde Y_t},$$where $X^{\widetilde\pi,\widetilde\kappa}$ is the corresponding wealth of strategy $(\widetilde\pi,\widetilde\kappa)$.  Since $(\pi^*,\kappa^*)\in\mathcal A_D(\widetilde Y;x)$, one can get $$u(X_t^*)e^{Y_t}=\mathcal{U}_t^{\pi^*,\kappa^*}=U_t^{\pi^*,\kappa^*}\leq u(X_t^*)e^{\widetilde Y_t}.$$Hence, we have $$\frac{e^{Y_t}}{1-\gamma} \leq \frac{e^{\widetilde Y_t}}{1-\gamma}.$$ By leveraging symmetry, repeating the arguments with the other strategy, we can get the reverse inequality.  Thus,  $Y=\widetilde Y$ up to indistinguishability by continuity. We also have $Z=\widetilde Z$ $\dd t\otimes\dd\mathbb P$-a.e.  from  the semimartingale decomposition property. The proof is complete.
\end{proof}

\begin{remark}
Under the conditions of Theorem~\ref{uniqueness},  BSDE  \eqref{eq:mainbsde} has a unique solution in the stated class. Consequently, both the admissible class $\mathcal A_D(Y;x)$ and the optimal value $V(x)=u(x)e^{Y_0}$ are independent of the choice of BSDE solution within that class.
\end{remark}

\section{A stochastic volatility example}\label{sec:examples}  

We illustrate the market conditions of Theorems~\ref{th:main} and~\ref{thm:power1} in a Heston-type model whose risk-free rate depends on past variance. The history dependence leads to a non-Markovian specification, yet still allows direct verification via exponential moments of the integrated variance.   Following Section~4 of \cite{FTZ26}, we reduce the required exponential integrability to an explicit condition on the model coefficients.

Consider a Heston-type stock model \cite{H93} with a CIR variance process in \cite{CIR85}.  Let $d\geq2$ and let $e,v\in\mathbb R^d$ be unit vectors with $|e^\top v|<1$. The model is
\begin{align*}
 \dd\nu_t&=a(\bar\nu-\nu_t)\dd t+\eta\sqrt{\nu_t}\,e^\top\dd B_t,\nonumber\\
 \frac{\dd S_t}{S_t}&=(r_t+\lambda\nu_t)\dd t+\sqrt{\nu_t}\,v^\top\dd B_t,\\
 r_t&=\rho_0+\rho_1\nu_t+\rho_2\frac{\nu_{(t-h)^+}}{1+\nu_{(t-h)^+}}.
\end{align*} Here $a,\bar\nu,\eta,\nu_0>0$, $2a\bar\nu\geq\eta^2$, $h\in(0,T)$, and $\rho_0,\rho_1,\lambda\in\mathbb R$, with $\rho_2\in\mathbb R$ and $\rho_{2}\neq 0$.  The Feller condition ensures $\nu_t>0$. The risk-free rate depends on past variance and is therefore not a function of the current variance alone.  The market coefficients satisfy
$$\Sigma_t=\nu_t,\qquad \mu_t=\lambda\nu_t,\qquad\theta_t=\lambda\sqrt{\nu_t}\,v,\qquad |\theta_t|^2=\lambda^2\nu_t,$$which means
\begin{equation}\label{eq:heston}
\int_0^T(|r_t|+|\theta_t|^2)\dd t
\leq (|\rho_0|+|\rho_2|)T
  +( |\rho_1|+\lambda^2)\int_0^T\nu_t\dd t.
\end{equation}
Thus,  it suffices to verify an exponential moment for the integrated variance. We have the standard CIR estimate 
\begin{equation}\label{eq:CIR}
 \E\left[e^{q\int_0^T\nu_t\dd t}\right]<+\infty\qquad\text{if }q\geq0\text{ and }2\eta^2q<a^2.
\end{equation} 
See Lemma~C.1 of \cite{X17} and its application in Proposition~4.1 of \cite{FTZ26}.  See also Proposition~3.2 of \cite{CR16} for the finite horizon moment estimates.

We now employ this estimate to verify the conditions on the market coefficients  stated in Theorems~\ref{th:main} and~\ref{thm:power1}.  In Cases $(ii)$--$(iv)$, take $k\geq k_0$ as in Theorem~\ref{th:main}. In Case $(i)$, take $k>C_{\mathrm{ez}}$ and $p>p_0$ as in Theorem~\ref{thm:power1}. The resulting CIR moment order is
\begin{equation}\label{eq:modelorder}
 q=
 \begin{cases}
 p(|\rho_1|+\lambda^2),&\text{in Case $(i)$},\\
 kC_{\mathrm{ez}}(|\rho_1|+\lambda^2),
   &\text{in Cases $(ii)$--$(iv)$}.
 \end{cases}
\end{equation}

\begin{proposition}\label{pro:heston}
In the above model, let $q$ be chosen as in \eqref{eq:modelorder}. Assume
\begin{equation}\label{eq:modelcond}
 2\eta^2q<a^2.
\end{equation}
In Case $(i)$,  we also assume $\rho_1\geq0$. Then the characterizing BSDE \eqref{eq:mainbsde} admits  a solution satisfying \eqref{eq:solutionclass}, and the corresponding feedback strategy belongs to $\mathcal A_D(Y;x)$ and is optimal, with $V(x)=u(x)e^{Y_0}$.
\end{proposition}
\begin{proof}
In Cases $(ii)$--$(iv)$, by \eqref{eq:heston} and \eqref{eq:CIR}, one gets
$$\E\left[e^{kC_{\mathrm{ez}}\int_0^T(|r_t|+|\theta_t|^2)\dd t}\right]\leq e^{kC_{\mathrm{ez}}(|\rho_0|+|\rho_2|)T}
\E\left[e^{q\int_0^T\nu_t\dd t}\right]<+\infty.$$ Hence \eqref{eq:marketparameter} holds, and the conclusion follows from Theorem~\ref{th:main}. In Case $(i)$,  the same estimate with order $p$ in place of
$kC_{\mathrm{ez}}$ ensures \eqref{eq:power1market} holds.  Moreover, $r_t\geq\rho_0-|\rho_2|\geq-(|\rho_2|-\rho_0)^+$.   By Theorem~\ref{thm:power1}, we  complete the proof.
\end{proof}

For a concrete selection, take
$$T=1,\quad a=2,\quad\bar\nu=\nu_0=0.04,\quad\eta=0.3, \qquad \rho_0=0.02,\quad \rho_1=0.01,\quad\lambda=0.05,$$
$h=1/4$ and $\rho_2=0.01$, and $b=\delta=0.05$. The Feller condition holds since $2a\bar\nu=0.16>0.09=\eta^2$. Choose $\alpha$ and $d_\alpha$ as in Section~\ref{sec:power} and set $\varepsilon_0=\lambda_\alpha/(8d_\alpha)$. For each preference pair in Table~\ref{tab:model}, it determines $\varepsilon_0=1/288$.  The choices in Table~\ref{tab:model} satisfy \eqref{eq:powerthreshold} and \eqref{eq:power1threshold}.  In all four cases, $q<a^2/(2\eta^2)\approx22.22$, so Proposition~\ref{pro:heston} holds. In Cases $(ii)$--$(iv)$, we may also take $\rho_1=-0.01$. 
\begin{table}[htbp]
\centering
\caption{A parameter choice for each preference regime}
\label{tab:model}
\renewcommand{\arraystretch}{1.15}
\begin{tabular}{@{}ccccc@{}}
\toprule
Case & $(\gamma,\psi)$ & $k$ & Market order & $q$\\
\midrule
$(i)$   & $(2,1.5)$   & $50$  & $p=173$                  & $2.1625$\\
$(ii)$  & $(0.5,1.5)$ & $230$ & $kC_{\mathrm{ez}}=690$   & $8.6250$\\
$(iii)$ & $(2,0.75)$  & $173$ & $kC_{\mathrm{ez}}=173$   & $2.1625$\\
$(iv)$  & $(0.5,0.5)$ & $230$ & $kC_{\mathrm{ez}}=690$   & $8.6250$\\
\bottomrule
\end{tabular}
\end{table}

The choices in Table~\ref{tab:model} also satisfy the conditions of
Theorem~\ref{uniqueness}. For $\varepsilon_0=1/288$, the additional
bounds are $k>49$ in Case~$(i)$ and $k>146$ in Cases~$(ii)$--$(iv)$.
For $k=50$ in Case~$(i)$, \eqref{eq:power1threshold} gives
$p_0\approx172.33<173$.

\begin{remark}
The direct entropy criterion in Case~$(iii)$ can apply when the market moment in Lemma~\ref{lem:power} fails for every choice of powers with the specified weight and coefficient bounds. Keep the parameters of Case~$(iii)$ in Table~\ref{tab:model} and replace $\rho_1$ by $-6$. Then $\beta=3$ and $C_{\mathrm{ez}}=1$.

For the entropy estimate, take $k=3>\max\{2,C_{\mathrm{ez}}\}$. Since
$$m_t=|r_t|+\frac12|\theta_t|^2 \leq |\rho_0|+|\rho_2|+(|\rho_1|+\lambda^2/2)\nu_t=0.03+(6+\lambda^2/2)\nu_t,$$the required CIR order is $3(6+0.05^2/2)\approx18.00<a^2/(2\eta^2)$. Thus \eqref{eq:CIR} implies \eqref{eq:bsdemoment}, and Theorem~\ref{thm:entropy} verifies optimality.

For the power estimate, \eqref{eq:alpha} and \eqref{eq:lambda-alpha} give $\alpha=1/4$ and $\lambda_\alpha=1/32$. The bound in \eqref{eq:K-guji} uses $d_\alpha=2(1-\alpha)^2=9/8$. Every pair $1<q<p<1+2\lambda_\alpha/d_\alpha$ in Lemma~\ref{lem:power} satisfies
$$\frac{q d_{\alpha,p}}{p-q}>\frac{d_\alpha^2}{2\lambda_\alpha}=20.25.$$
Since $|r_t|\geq6\nu_t-0.03$, the moment of $\Lambda_T$ at that order requires a CIR moment of order greater than $6(20.25)=121.5$. By Proposition~3.2 in \cite{CR16}, the critical time for the CIR moment of order $120$ is
$$ \left.\frac{2}{\sqrt{2\eta^2 q-a^2}} \left(\frac{\pi}{2}+\arctan\frac{a}{\sqrt{2\eta^2 q-a^2}}\right) \right|_{q=120,\,a=2,\,\eta=0.30} \approx0.96<T.$$
The requisite moment of $\Lambda_T$ is therefore infinite for all such pairs.

\end{remark}

\section{Conclusions}\label{sec:8}
We study finite horizon Epstein--Zin consumption and investment in incomplete non-Markovian markets with unbounded coefficients. Explicit consumption moment conditions ensure well-posedness, monotonicity, and concavity of utility. Under a unified admissibility condition valid for all four preference regimes, verification reduces to the class $(D)$ property of the normalized candidate utility. A direct entropy argument exploits the damping effect of consumption in Case~$(iii)$, while weighted power estimates verify optimality across the four regimes under a sufficiently high finite-order exponential market moment and the prescribed regime-specific assumptions. The power estimates also establish uniqueness of the characterizing BSDE under stronger exponential moment conditions by verifying mutual admissibility of feedback strategies.  The stochastic volatility example illustrates how the direct entropy criterion can verify optimality at market moment orders lower than those demanded by the power criterion.


\section*{Acknowledgments}
The authors acknowledge financial support from the National Natural Science Foundation of China (Grants No. 12631016, 12671583) and NSF of Jiangsu Province (BK20262150). Part of this work was completed in July 2026, during Ying Hu’s visit to the School of Mathematics, China University of Mining and Technology.  During the preparation of this work, the authors used DeepSeek and ChatGPT to assist with language editing and to check mathematical arguments. The authors reviewed and edited the output and take full responsibility for the article.

\appendix
\renewcommand{\thetheorem}{\Alph{section}.\arabic{theorem}}
\renewcommand{\thelemma}{\Alph{section}.\arabic{lemma}}
\renewcommand{\theproposition}{\Alph{section}.\arabic{proposition}}

\section{Proofs of Section \ref{sec:2}}\label{app:utilityproperties}

\textbf{Proof of Proposition \ref{pro:EZ-exist}.}  We divide the analysis into three cases based on the growth behavior of  $F$ with respect to the variable $y$.   

Case $(a)$:  $\beta<0$, which includes $\{\psi>1, \gamma>1\}\cup \{\psi<1, \gamma<1\}$.  Here, 
$F(s,c_{s},y)=b\beta e^{-\delta s}c_{s}^{1-1/\psi}(y^{+})^{1-1/\beta}$.  Since $F$ is decreasing and has a general growth in $y$,  then by Theorems 6.2 and 6.3 in \cite{BDHPS03}, one can get BSDE \eqref{eq:BSDE-EZ-trans} admits a unique $L^{1}$ solution satisfying the requirements. 
Besides, since $c_{T}>0$, the strictly positive property of $Y$ follows from the strict comparison theorem as in \cite{X17}.

Case $(b)$: $0<\beta<1$. In this situation, $F$ is decreasing in $y$, 
but it has a singularity at $y=0$.   Two sub-cases arise: either $\psi>1$ and $\frac{1}{\psi}<\gamma<1$, or $\psi<1$ and $\frac{1}{\psi}>\gamma>1$. To overcome this issue,  \cite{HLT26} adopted the truncation method and solved the first sub-case.  The second sub-case can be handled in a completely analogous manner. For the reader's convenience, we provide a sketch of proof for both ranges of $\psi$ as follows. 

Specifically, we construct truncated BSDE, for $m\geq1$,  
\begin{align}\label{eq:BSDE-EZ-trans-jieduan}
Y^{m}_t =(e^{-\delta \beta T}(c_{T})^{1-\gamma})\wedge m+ \int_t^T F_{m}\big(s, c_s,Y^{m}_s\big) \dd s-\int_{t}^{T}Z^{m}_{s}\cdot\dd B_{s}, \qquad t\in[0,T],
\end{align}where the truncated generator is
$$F_{m}(s,c_{s},y)=b\beta e^{-\delta s}((c_{s})^{1-1/\psi}\wedge m) (y\vee \frac{1}{m})^{1-1/\beta}.$$
One can get BSDE \eqref{eq:BSDE-EZ-trans-jieduan} admits a unique solution $(Y^{m}, Z^{m})$, where $Y^{m}$ is bounded (depending on $m$) and $\E[\int_{0}^{T}|Z^{m}_{s}|^{2}ds]<+\infty$.  Besides, since terminal value and $F_{m}$ are both increasing in $m$, by comparison theorem one has $$0<\E[(e^{-\delta\beta T}(c_{T})^{1-\gamma})\wedge 1 | \mathscr{F}_{t}]\leq Y^{1}_{t}\leq Y_{t}^{m}, \quad m\geq1,\quad t\in[0,T],$$where 
the strict positivity of first conditional expectation is from $c_{T}>0$.

Applying It\^{o}'s formula to $(Y^{m})^{1/\beta}$ and taking conditional expectation (after choosing stopping
time and taking the limit), one can derive that 
\begin{align*}
(Y_{t}^{m})^{1/\beta}&\leq \mathbb{E}\left[(Y_{T}^{m})^{1/\beta}+\frac{1}{\beta}\int_{t}^{T}(Y_{s}^{m})^{1/\beta-1}F_{m}(s,c_{s},Y_{s}^{m})\dd s\big|\mathscr{F}_{t}\right]\\
&\leq \mathbb{E}\left[e^{-\delta T}(c_{T})^{1-1/\psi}+\int_{t}^{T}be^{-\delta s}c_{s}^{1-1/\psi}\dd s\big|\mathscr{F}_{t}\right].
\end{align*}
Hence, we can define the upper bound of $Y^{m}$ by 
$$\bar{Y}_{t}:=\Big(\mathbb{E}[e^{-\delta T}(c_{T})^{1-1/\psi}+\int_{t}^{T}be^{-\delta s}c_{s}^{1-1/\psi}\dd s|\mathscr{F}_{t}]\Big)^{\beta},$$and $\bar{Y}$ is of class $(D)$.  Then, applying the localization technique in 
Section 4  of \cite{BH06} yields the results.  The uniqueness is from the decreasing property of $F$ in $y$. 

Case $(c)$: $\beta>1$. It includes either $\psi>1$ and $1>\frac{1}{\psi}>\gamma$, or $\psi<1$ and $1<\frac{1}{\psi}<\gamma$.   In this situation, $F$ is increasing in $y$.   By Young's inequality, one gets that
\begin{align*}
F(s, c_{s}, y)=b\beta e^{-\delta s}c_{s}^{1-1/\psi}(y^{+})^{1-1/\beta}
&=((b\beta)^{\beta} e^{-\delta\beta s}c_{s}^{1-\gamma})^{1/\beta}(y^{+})^{1-1/\beta}\\
&\leq \frac{1}{\beta}(b\beta)^{\beta} e^{-\delta\beta s}c_{s}^{1-\gamma}+(1-\frac{1}{\beta})|y|.
\end{align*}Since $\mathbb{E}[c_{T}^{1-\gamma}+\int_0^T c_t^{1-\gamma} \dd t]<+\infty$,  by Remark 5.2 $(ii)$ of \cite{FHT26b}, one gets that  BSDE \eqref{eq:BSDE-EZ-trans} admits a unique positive $L^{1}$ solution $(Y, Z)$ such that $Y$ is of class $(D)$.   

For the situation $\beta=1$,  $f(c,v)=bu(c)-\delta v$, and the condition in (c) is exactly $\E[|u(c_T)|+\int_0^T|f(c_t,0)|\dd t]<+\infty$.  The linear $L^1$ result in \cite{BDHPS03} provides existence and uniqueness and the corresponding results.

Finally, we verify the integrability of the generator uniformly across the three cases.  Since $Y>0$, the generator $F(t,c_t,Y_t)$ has a constant sign, and  it is nonnegative when $\beta>0$ and nonpositive when $\beta<0$. Define $$\tau_n=\inf\{t\in[0,T]:\int_0^t(|F(s,c_s,Y_s)|+|Z_s|^2)\dd s\ge n\}\wedge T, \quad n\geq1.$$ Then $\tau_n\uparrow T$ almost surely, and the stopped stochastic integral is a square-integrable martingale. By taking expectations in the transformed utility BSDE, one has 
$$
\mathbb E\Big[\int_0^{\tau_n}|F(s,c_s,Y_s)|\dd s\Big]=\left|Y_0-\mathbb E [Y_{\tau_n}]\right|\le Y_0+\sup_{\tau\le T}\mathbb E [Y_\tau]<+\infty,
$$
where the upper bound is independent of $n$, since $Y$ is positive
and of class $(D)$. By monotone convergence theorem,
$\mathbb E[\int_0^T|F(s,c_s,Y_s)|\dd s]<+\infty.$  Since $f(c_t,U_t^c)=\frac{e^{\delta\beta t}}{1-\gamma}[F(t,c_t,Y_t)-\delta\beta Y_t]$, it yields
$$\mathbb E\Big[\int_0^T|f(c_t,U_t^c)|\dd t\Big]
\le k_{1}\left(
\mathbb E\Big[\int_0^T|F(t,c_t,Y_t)|\dd t\Big]
+\sup_{\tau\le T}\mathbb E [Y_\tau]\right)
<+\infty,
$$
where $k_{1}>0$ depends only on the preference parameters and $T$. It completes the proof. \hfill$\Box$

We first establish a comparison principle for positive subsolutions and supersolutions of the transformed utility BSDE.

\begin{lemma}\label{lem:positivecomparison}
Let $F$ be given by \eqref{eq:F-generatorfunction}, and fix $c\in\mathcal C$, with $c>0$ $\dd t\otimes\dd\mathbb P$-a.e.  when $\psi<1$.  Let $Y^1,Y^2$ be positive continuous processes with $Y_T^1\leq Y_T^2$ and
$$\dd Y_t^1=-F(t,c_t,Y_t^1)\dd t+\dd A_t^1+\dd M_t^1, \qquad  \dd Y_t^2=-F(t,c_t,Y_t^2)\dd t-\dd A_t^2+\dd M_t^2,$$
where $A^1,A^2$ are increasing continuous processes of finite variation and $M^1,M^2$ are continuous local martingales. Suppose $\int_0^T |F(t,c_t,Y_t^i)|\dd t<+\infty$ almost surely for $i=1,2$. If $Y^1$ is of class $(D)$, then almost surely $Y_t^1\leq Y_t^2$ for all $t\in[0,T]$.
\end{lemma}
\begin{proof}
$(i)$ $\beta\leq1$ ($\beta\ne0$). As in the comparison argument in Step 3 of the proof of Proposition 2.2 in \cite{X17}, we use the monotonicity of $F$ and the class $(D)$ property. Indeed,
$$F_y(t,c_t,y)=b(\beta-1)e^{-\delta t}c_t^{1-1/\psi}y^{-1/\beta}\leq0,\qquad y>0.$$It\^o--Tanaka's formula indicates that $(Y^1-Y^2)^+$ is a local submartingale. Since $(Y^1-Y^2)^+\leq Y^1$, it is of class $(D)$, and hence a submartingale. Consequently,
$$(Y_t^1-Y_t^2)^+\leq\E[(Y_T^1-Y_T^2)^+\mid\mathscr{F}_t]=0.$$Although \cite{X17} dealt with $\beta<0$, the same argument is also valid  for $0<\beta\leq1$,  including $\beta=1$ when $F$ is independent
of $y$.

$(ii)$ $\beta>1$. We adapt the power transformation and $\theta$-method argument in the proof of Theorem 5.1  of \cite{FHT26b}; see also \cite{BH08} for the $\theta$-method. 

Denote $\dd M_t^i=Z_t^i\cdot\dd B_t$ and set
$$\widetilde Y_t^i=(Y_t^i)^{1/\beta},\qquad \widetilde Z_t^i=\frac1\beta(Y_t^i)^{1/\beta-1}Z_t^i, \qquad i=1,2. $$For $\eta\in(0,1)$, let $$\widetilde Y^\eta=\widetilde Y^1-\eta\widetilde Y^2,
 \qquad \widetilde Z^\eta=\widetilde Z^1-\eta\widetilde Z^2. $$
 By applying  It\^o's formula to $\widetilde Y^\eta$, one gets that  
 \begin{align*}
 \dd\widetilde Y_t^\eta={}&-\big( \widetilde F(t,\widetilde Y_t^1,\widetilde Z_t^1) -\eta\widetilde F(t,\widetilde Y_t^2,\widetilde Z_t^2)
 \big)\dd t+\widetilde Z_t^\eta\cdot\dd B_t\\
 &+\frac1\beta(Y_t^1)^{1/\beta-1}\dd A_t^1+\frac{\eta}{\beta}(Y_t^2)^{1/\beta-1}\dd A_t^2.
\end{align*}The last two terms are nonnegative. Here,  the generator  $\widetilde F(t,y,z)$ is defined as follows
\begin{equation*}
 \widetilde F(t,y,z)=be^{-\delta t}c_t^{1-1/\psi}+\frac{\beta-1}{2}\frac{|z|^2}{y},\qquad y>0,
\end{equation*}and it is jointly convex in $(y,z)$.  On the set $\{\widetilde Y^\eta>0\}$, the convexity of  $\widetilde F$ implies
\begin{align*}
 \widetilde F(t,\widetilde Y_t^1,\widetilde Z_t^1)-\eta\widetilde F(t,\widetilde Y_t^2,\widetilde Z_t^2)
 &\leq(1-\eta)\widetilde F\left(t,\frac{\widetilde Y_t^\eta}{1-\eta}, \frac{\widetilde Z_t^\eta}{1-\eta}\right)\\
 &=(1-\eta)be^{-\delta t}c_t^{1-1/\psi}+\frac{\beta-1}{2} \frac{|\widetilde Z_t^\eta|^2}{\widetilde Y_t^\eta}.
\end{align*}Hence, on $\{\widetilde Y_t^\eta>0\}$,  we have 
$$\dd\widetilde Y_t^\eta\geq-\Big((1-\eta)be^{-\delta t}c_t^{1-1/\psi}+\frac{\beta-1}{2}\frac{|\widetilde Z_t^\eta|^2}{\widetilde Y_t^\eta}
 \Big)\dd t+\widetilde Z_t^\eta\cdot\dd B_t.$$
Applying the generalized It\^o's formula to $((\widetilde Y^\eta)^+)^\beta$, the quadratic terms cancel since
$$-\beta(\widetilde Y_t^\eta)^{\beta-1} \frac{\beta-1}{2} \frac{|\widetilde Z_t^\eta|^2}{\widetilde Y_t^\eta}+\frac{\beta(\beta-1)}2(\widetilde Y_t^\eta)^{\beta-2} |\widetilde Z_t^\eta|^2=0$$
on $\{\widetilde Y_t^\eta>0\}$. Hence, 
\begin{align}\label{eq:tildeYbijiao} \dd((\widetilde Y_t^\eta)^+)^\beta\geq-\beta(1-\eta)be^{-\delta t}c_t^{1-1/\psi} ((\widetilde Y_t^\eta)^+)^{\beta-1}\dd t+\dd M_t^\eta,\end{align}where $M_t^\eta=\beta\int_0^t ((\widetilde Y_s^\eta)^+)^{\beta-1}\widetilde Z_s^\eta\cdot\dd B_s$ is a continuous local martingale. 
Since $(\widetilde Y_t^\eta)^+\leq\widetilde Y_t^1$, the inequality \eqref{eq:tildeYbijiao}  implies that 
$$\dd((\widetilde Y_t^\eta)^+)^\beta \geq -(1-\eta)F(t,c_t,Y_t^1)\dd t+\dd M_t^\eta.$$

Fix $t<T$ and, for $n\geq1$, set
$$\tau_n=\inf\left\{u\in[t,T]\colon \int_t^u F(s,c_s,Y_s^1)\dd s\geq n\right\}\wedge T.$$By the preceding differential inequality, 
$((\widetilde Y^\eta)^+)^\beta+(1-\eta)\int_t^{\cdot} F(s,c_s,Y_s^1)\dd s$  is a local submartingale on $[t,\tau_n]$.   It is nonnegative and bounded above by $Y_{\cdot\wedge\tau_n}^1+(1-\eta)n$.  Since $Y^1$ is of class $(D)$,  $((\widetilde Y^\eta)^+)^\beta+(1-\eta)\int_t^{\cdot} F(s,c_s,Y_s^1)\dd s$ is also of class $(D)$ on $[t,\tau_n]$ and hence a submartingale.  Therefore
$$ ((\widetilde Y_t^\eta)^+)^\beta\leq
 \E\left[((\widetilde Y_{\tau_n}^\eta)^+)^\beta\mid\mathscr F_t\right]
 +(1-\eta)n .$$
Fix $n$ and let $\eta\uparrow1$. The terminal term is bounded by $Y_{\tau_n}^1$, which is integrable, and converges to zero on $\{\tau_n=T\}$ because $Y_T^1\leq Y_T^2$.  By conditional
dominated convergence,
$$
 \big((\widetilde Y_t^1-\widetilde Y_t^2)^+\big)^\beta
 \leq \E\left[
 Y_{\tau_n}^1\mathbf{1}_{\{\tau_n<T\}}
 \,\middle|\,\mathscr F_t
 \right].
$$
By pathwise integrability, $\tau_n=T$ for all sufficiently large
$n$, almost surely. Since $Y^1$ is of class $(D)$, the right-hand
side converges to zero in $L^1$. Hence, we have almost surely $Y_t^1\leq Y_t^2$ for all $t\in[0,T]$ by continuity.
\end{proof}

\textbf{Proof of Proposition \ref{pro:c-comparison}}. 
By the formulations of terminal value and the generator of  BSDE \eqref{eq:BSDE-EZ-trans},  since $c_t\ge\bar c_t$ $\dd t\otimes\dd\mathbb{P}$-a.e.  and $c_T\ge\bar c_T$,   we have $F(t,\bar c_t,y)\le F(t,c_t,y)$ and $\bar Y_T\le Y_T$ when $\gamma<1$, while $F(t,c_t,y)\le F(t,\bar c_t,y)$ and $Y_T\le\bar Y_T$ when $\gamma>1$.

For example, if $\gamma<1$,
$$\dd\bar Y_t=-F(t,c_t,\bar Y_t)\dd t +\bigl[F(t,c_t,\bar Y_t)-F(t,\bar c_t,\bar Y_t)\bigr]\dd t+\bar Z_t\cdot\dd B_t.$$
The term in the bracket is nonnegative, so $\bar Y$ is a subsolution for the generator of the equation for $Y$.  It follows from Lemma~\ref{lem:positivecomparison} that $Y\geq\bar Y$.   Therefore, 
$$U_t^c-U_t^{\bar c}=\frac{e^{\delta\beta t}}{1-\gamma}(Y_t-\bar Y_t)\ge0.$$ 
The result for $\gamma>1$ follows similarly. \hfill$\Box$

\textbf{Proof of Proposition \ref{pro:concavity}}. We only need to consider $\lambda\in(0,1)$. For any $\lambda\in(0,1)$,  if $s<0$, then by convexity of $x^{s}$, one has $$(\lambda x+(1-\lambda)y)^s\leq\lambda x^s+(1-\lambda)y^s,\quad x,y>0,$$ and if $0<s<1$,  we also have $$(\lambda x+(1-\lambda)y)^s\leq\lambda^s x^s+(1-\lambda)^s y^s\leq x^s+y^s,\quad x,y\geq0$$ by subadditivity. Therefore, 
if $c^{1}$ and $c^{2}$ satisfy the conditions of  Proposition~\ref{pro:EZ-exist},  one can verify that $c^\lambda$ satisfies the same consumption conditions by the above inequalities.

Now for $i=1,2,\lambda$, let $(Y^i,Z^i)$ solve \eqref{eq:BSDE-EZ-trans} for $c^i$.  Motivated by the comparison approaches  in  \cite{X17} or \cite{SS99},  
we define a bivariate function  $\Phi$ as follows
\begin{align}\label{eq:PHI}
 \Phi(y_1,y_2)=[\lambda y_1^{1/(1-\gamma)}+(1-\lambda)y_2^{1/(1-\gamma)}]^{1-\gamma}, \quad y_{1},y_{2}>0.
\end{align}
Denote $\widehat Y_t=\Phi(Y_t^1,Y_t^2)$, for $t\in[0,T]$.  By the concavity property of  the function $y\mapsto y^{1-\gamma}/(1-\gamma)$,  one derives
\begin{align}\label{eq:HatY}
 \frac{\lambda Y_t^1+(1-\lambda)Y_t^2}{1-\gamma}\leq \frac{\widehat Y_t}{1-\gamma}.
\end{align}
Therefore, if we can establish the inequality
\begin{align}\label{eq:hatY-Ylambda}
\frac{\widehat Y_t}{1-\gamma}\leq \frac{Y_t^\lambda}{1-\gamma},
\end{align}
then by \eqref{eq:HatY} and the formulation $Y^{i}_{t}=(1-\gamma)e^{-\delta\beta t} U^{c^{i}}_{t}$,  one can finally get 
\begin{align}\label{eq:u-concave}
U^{c^\lambda}\ge\lambda U^{c^{1}}+(1-\lambda)U^{c^{2}}.
\end{align}

Next, we show \eqref{eq:hatY-Ylambda}.  Noting that $(Y_T^i)^{1/(1-\gamma)}=e^{-\delta\beta T/(1-\gamma)}c_T^i$, we have $\widehat Y_T=Y_T^\lambda$. 
Moreover,  by the definition of $\widehat Y$, one gets  $$
0<\min\{Y_t^1,Y_t^2\}
\leq\widehat Y_t
\leq\max\{Y_t^1,Y_t^2\}
\leq Y_t^1+Y_t^2,$$so $\widehat Y$ is also of class $(D)$.

Denote $\partial_{i}\Phi_{t}:=\partial_{i}\Phi(Y_t^1,Y_t^2)$ and $\partial^{2}_{ij}\Phi_{t}:=\partial^{2}_{ij}\Phi(Y_t^1,Y_t^2)$, $i,j=1,2$,  for derivatives of $\Phi$ at the point $(Y_t^1,Y_t^2)$, by It\^o's formula, one gets
\begin{align*}
 \dd\widehat Y_t=-F(t,c_t^\lambda,\widehat Y_t)\dd t+(1-\gamma)\dd A_t+\widehat Z_t\cdot\dd B_t,  \qquad \widehat Z_t:=Z_t^1\partial_{1}\Phi_{t}+Z_t^2 \partial_{2}\Phi_{t}, 
\end{align*} where $A_0=0$ and
$$(1-\gamma)\dd A_t:=\Big( F(t,c_t^\lambda,\widehat Y_t) -\sum_{i=1}^2 F(t,c_t^i,Y_t^i)  \partial_{i}\Phi_{t} +\frac{1}{2}\sum_{i,j=1}^2\partial^{2}_{ij}\Phi_{t} ~Z_t^i\cdot Z_t^j \Big)\dd t.$$
Once $A$ is shown to be increasing,  then from Lemma  \ref{lem:positivecomparison}, we can  obtain \eqref{eq:hatY-Ylambda}. 
In fact, 
\begin{align*} 
\dd A_{t}&=\frac{F(t,c_t^\lambda,\widehat Y_t)
       -F(t,c_t^1,Y_t^1)\partial_{1}\Phi_{t}-F(t,c_t^2,Y_t^2)\partial_{2}\Phi_{t}}
       {1-\gamma}\dd t+\frac{1}{2}\frac{\sum_{i,j=1}^2\partial^{2}_{ij}\Phi_{t} Z_t^i\cdot Z_t^j }{1-\gamma}\dd t\\
       &:=\text{I}(t)\dd t+\frac{1}{2}\text{II}(t)\dd t.
\end{align*}
Denote $x_i=(Y_t^i)^{1/(1-\gamma)}$ for $i=1,2$
and $x_\lambda=\lambda x_1+(1-\lambda)x_2$, then $Y_{t}^{1}=x_{1}^{1-\gamma}$, $Y_{t}^{2}=x_{2}^{1-\gamma}$ and $\widehat Y_{t}=(\lambda x_1+(1-\lambda)x_2)^{1-\gamma}=x_{\lambda}^{1-\gamma}$, by \eqref{eq:PHI}. 

For any $c$ and $x>0$, one has 
$$\frac{F(t,c,x^{1-\gamma})}{1-\gamma}=x^{-\gamma}J(t,c,x),$$
where  $J(t,c,x)=\frac{be^{-\delta t}}{1-1/\psi}c^{1-1/\psi}x^{1/\psi}$.  Since
$\partial_{1}\Phi_{t}=\lambda x_\lambda^{-\gamma}x_1^\gamma$ and 
$\partial_{2}\Phi_{t}=(1-\lambda)x_\lambda^{-\gamma}x_2^\gamma$, then we have that 
\begin{align*}
 \text{I}(t)=x_\lambda^{-\gamma}
 \big(J(t, c_t^\lambda,x_\lambda)-\lambda J(t, c_t^1,x_1)-(1-\lambda)J(t, c_t^2,x_2)\big) \geq0,
\end{align*}where the last inequality is from the joint concavity of $J(t,\cdot,\cdot)$. 

For the second term $\text{II}(t)$, by direct calculation, one gets  $\partial_{11}^2\Phi_t=\frac{\gamma\lambda(1-\lambda)}{1-\gamma}x_\lambda^{-\gamma-1}x_1^{2\gamma-1}x_2$, 
$\partial_{22}^2\Phi_t
=\frac{\gamma\lambda(1-\lambda)}{1-\gamma}
 x_\lambda^{-\gamma-1}x_1x_2^{2\gamma-1}
$ and $
\partial_{12}^2\Phi_t
=\partial_{21}^2\Phi_t
=-\frac{\gamma\lambda(1-\lambda)}{1-\gamma}
 x_\lambda^{-\gamma-1}x_1^\gamma x_2^\gamma$. Putting these into  $\text{II}(t)$, one finally derives that 
 \begin{align*}
\text{II}(t)&=\frac{1}{1-\gamma}
\left(\partial_{11}^2\Phi_t|Z_t^1|^2+2\partial_{12}^2\Phi_t Z_t^1\cdot Z_t^2+\partial_{22}^2\Phi_t|Z_t^2|^2
\right)\\
&=\frac{\gamma\lambda(1-\lambda)}{(1-\gamma)^2}
 x_\lambda^{-\gamma-1}x_1x_2
 \left(
 x_1^{2\gamma-2}|Z_t^1|^2
 -2x_1^{\gamma-1}x_2^{\gamma-1}Z_t^1\cdot Z_t^2
 +x_2^{2\gamma-2}|Z_t^2|^2
 \right)\\
&=\frac{\gamma\lambda(1-\lambda)}{(1-\gamma)^2}
 x_\lambda^{-\gamma-1}x_1x_2
 \left| x_1^{\gamma-1}Z_t^1-x_2^{\gamma-1}Z_t^2\right|^2 \geq0.
\end{align*}
Therefore,  $A$ is increasing. And \eqref{eq:hatY-Ylambda} holds from Lemma  \ref{lem:positivecomparison}.  According to the transformation between $Y^{i}_{t}$ and $U^{c^{i}}_{t}$,  one can finally get \eqref{eq:u-concave}.   \hfill$\Box$

\section{Proofs of Sections \ref{sec:3} and \ref{sec:bsde}}\label{app:bsde}

\textbf{Proof of Proposition \ref{pro:principle}.}  We adopt the martingale argument from Proposition 3.2 in \cite{FTZ26}, together with the recursive comparison method from Lemma B.1 and Theorem 2.14 in \cite{X17}. 

$(i)$  Fix $(\pi,\kappa)\in\mathcal A_D(Y;x)$. We will check the drift and stochastic terms for $G^{\pi,\kappa}$.  By \eqref{eq:aggregator},
$$c_t^{1-1/\psi}=\frac{|1-1/\psi|}{b}\big((1-\gamma)U_t^{\pi,\kappa}\big)^{1/\beta-1} \big|f(c_t,U_t^{\pi,\kappa})+\delta\beta U_t^{\pi,\kappa}\big|.$$Since $(1-\gamma)U^{\pi,\kappa}$ is continuous and strictly positive on $[0,T]$, its power in the preceding display is bounded on each path.  Moreover, $c\in\mathcal C_a$ ensures that $f(c,U^{\pi,\kappa})$ is integrable. Hence,  $\int_0^T c_t^{1-1/\psi}\dd t<+\infty$ almost surely. Likewise, $(1-\gamma)\mathcal U^{\pi,\kappa}=X^{1-\gamma}e^Y$ is continuous and strictly positive, so \eqref{eq:aggregator} now yields $\int_0^T|f(c_t,\mathcal U_t^{\pi,\kappa})|\dd t<+\infty$ almost surely.

The remaining drift terms in \eqref{eq:drift} are pathwise integrable by \eqref{eq:pathint}, \eqref{eq:integstrategy}, and the assumptions on $(Y,Z)$. The stochastic integral term of $G^{\pi,\kappa}$ is $$\int_{0}^{\cdot}\mathcal U_{s}^{\pi,\kappa}\bigl((1-\gamma)\sigma_{s}^\top\pi_{s}+Z_{s}\big)\cdot \dd B_{s}.$$ Its integrand is locally square integrable since $\mathcal U^{\pi,\kappa}$ is pathwise bounded and both $\sigma^\top\pi$ and $Z$ are pathwise square integrable.  Since the drift is nonpositive by \eqref{eq:drift}, $G^{\pi,\kappa}$ is a local supermartingale.

Using the transformation in \eqref{eq:BSDE-EZ-trans}, define
$$\mathcal Y_t=e^{-\delta\beta t}(1-\gamma)U_t^{\pi,\kappa}\text{~~and~~} \widehat{\mathcal Y}_t=e^{-\delta\beta t}(1-\gamma)\mathcal U_t^{\pi,\kappa}.$$
Both processes are positive and of class $(D)$ by Definition~\ref{def:admD}, with common terminal value $e^{-\delta\beta T}X_T^{1-\gamma}$. The process $\mathcal Y$ solves \eqref{eq:BSDE-EZ-trans} for the consumption stream $c$.  
Denote $-\dd A_t$ for the nonpositive drift term in $\dd G_t^{\pi,\kappa}$, with $A$ increasing.  Then, according to the definition of $G^{\pi,\kappa}$,  the finite variation term of $\mathcal U_t^{\pi,\kappa}$ is  $-f(c_{t},\mathcal U_{t}^{\pi,\kappa})\dd t-\dd A_{t}$. Hence, the finite variation term in $\dd\widehat{\mathcal Y}_t$ is 
$$-F(t,c_t,\widehat{\mathcal Y}_t)\dd t-(1-\gamma)e^{-\delta\beta t}\dd A_t,$$where we used the formulations of $F$ and $f$.  By the sign of the last term, applying Lemma~\ref{lem:positivecomparison}, one gets $\mathcal Y\le\widehat{\mathcal Y}$ when $\gamma<1$ and $\widehat{\mathcal Y}\le\mathcal Y$ when $\gamma>1$.  Reversing the transformation, one gets  \eqref{eq:dominate} for either sign of $1-\gamma$. In particular, $U_0^{\pi,\kappa}\le u(x)e^{Y_0}$.

$(ii)$  The continuity and strict positivity of $\kappa^*$ imply that $\int_0^T\kappa_t^*\dd t<+\infty$ almost surely. By \eqref{eq:controls} and $\Sigma_t=\sigma_t\sigma_t^\top$,
$$ |\sigma_t^\top\pi_t^*|=\frac{1}{\gamma}|\theta_t+\sigma_t^\top\Sigma_t^{-1}\sigma_t Z_t| \le\frac{1}{\gamma}\big(|\theta_t|+|Z_t|\big).$$
Together with \eqref{eq:pathint} and the pathwise square integrability of $Z$, this yields \eqref{eq:integstrategy}. The corresponding wealth process $X^*$ given by \eqref{eq:wealth} is continuous and strictly positive. Since $X^*$, $\kappa^*$, and $e^Y$ are continuous and strictly positive, the aggregator $f(c^*,\mathcal U^{\pi^*,\kappa^*})$   is pathwise integrable by \eqref{eq:aggregator}. As in part~$(i)$, the Brownian integrand is locally square integrable. The drift vanishes at $(\pi^*,\kappa^*)$, so $G^{\pi^*,\kappa^*}$ is a local martingale.

If the candidate utility $\mathcal U^{\pi^*,\kappa^*}$ is of class $(D)$ and $c^*\in\mathcal C_a$, the strategy satisfies the admissibility conditions for either sign of $1-\gamma$. Moreover,  $\mathcal Y_t^{*}=e^{-\delta\beta t}(1-\gamma)U_t^{\pi^*,\kappa^*}$ and  $\widehat{\mathcal Y}_t^{*}=e^{-\delta\beta t}(1-\gamma)\mathcal U_t^{\pi^*,\kappa^*}$ are both positive class $(D)$ solutions of \eqref{eq:BSDE-EZ-trans} for $c^*$ with the same terminal value.  By Lemma~\ref{lem:positivecomparison}, they coincide, yielding \eqref{eq:optimalutility}.  The upper bound in part~$(i)$ then proves optimality and $V(x)=u(x)e^{Y_0}$.

Finally, for any stopping time $\tau\in[0,T]$,
$$ |G_\tau^{\pi^*,\kappa^*}| \le |U_\tau^{\pi^*,\kappa^*}|+\int_0^T|f(c_s^*,U_s^{\pi^*,\kappa^*})|\dd s.$$
Since $c^*\in\mathcal C_a$, the right-hand side is uniformly integrable over $\tau$. Hence, the local martingale $G^{\pi^*,\kappa^*}$ is a uniformly integrable martingale.
\hfill$\Box$

\textbf{Proof of Proposition \ref{pro:bsdeexist}.}  We first estimate $\mathcal H(t,0,z)$ by controlling $h(t,z)-(1-\gamma)r_t+\delta\beta$. Since $\mathsf M_t\theta_t=\theta_t/\gamma$ and $\mathsf M_t$ is positive definite, by completing the square, one  derives that
\begin{align*}
 h(t,z)-(1-\gamma)r_t+\delta\beta&=\frac{1}{2}(z+(1-\gamma)\theta_t)^\top\mathsf M_t(z+(1-\gamma)\theta_t)+\frac{1-\gamma}{2}|\theta_t|^2\\&\geq -\frac{(\gamma-1)^+}{2}|\theta_t|^2.
\end{align*}
For the upper bound, the quadratic form in \eqref{eq:h-generator} equals $|\theta_t+\sigma_t^\top\Sigma_t^{-1}\sigma_t z|^2$. Using $|\sigma_t^\top\Sigma_t^{-1}\sigma_t z|\leq |z|$ and Young's inequality, we obtain
\begin{align*}
 &h(t,z)-(1-\gamma)r_t+\delta\beta\\
 \leq &\frac{1}{2}|z|^2+ \frac{(1-\gamma)^+}{2\gamma} |\theta_t+\sigma_t^\top\Sigma_t^{-1}\sigma_t z|^2\\
 \leq &\left(\frac{1}{2}+\frac{(1-\gamma)^+}{\gamma}\right)|z|^2+\frac{(1-\gamma)^+}{\gamma}|\theta_t|^2\leq \frac{C_{\mathrm{ez}}}{2}|z|^2+\frac{(1-\gamma)^+}{\gamma}|\theta_t|^2.
\end{align*}
Adding $(1-\gamma)r_t+g(0)-\delta\beta$ to both estimates  and using the definitions of $a_{1}$ and $a_{2}$, one gets that
$$-a_{2t}\leq \mathcal H(t,0,z) \leq a_{1t}+\frac{C_{\mathrm{ez}}}{2}|z|^2.$$
Since $g$ is decreasing, 
\begin{equation}\label{eq:onesided}
 \mathcal H(t,y,z)\leq a_{1t}+\frac{C_{\mathrm{ez}}}{2}|z|^2 \text{~~if~~} y\geq0,\qquad
 \mathcal H(t,y,z)\geq-a_{2t}  \text{~~if~~}   y\leq0.
\end{equation}
Let $\varphi(u)=|g(0)|(e^{\frac{\psi}{|\beta|}u}-1)$ for $u\geq0$. Combining \eqref{eq:onesided} with $|g(y)-g(0)|\leq\varphi(|y|)$ together, one gets
\begin{align*}
\operatorname{sgn}(y)\mathcal H(t,y,z) \leq a_t+\frac{C_{\mathrm{ez}}}{2}|z|^2\text{~~~and~~~} |\mathcal H(t,y,z)| \leq a_t+\varphi(|y|)+\frac{C_{\mathrm{ez}}}{2}|z|^2.
\end{align*}
These bounds satisfy  (H1) and (H2) in \cite{FHT20}, with no linear term in (H1) and quadratic parameter $C_{\mathrm{ez}}$. Here, $\mathcal H$ is continuous in $(y,z)$,  and $\varphi$ is continuous and nondecreasing with $\varphi(0)=0$. 

Since $k>C_{\mathrm{ez}}$, we may take $p=k/C_{\mathrm{ez}}>1$ in Proposition 1 (ii) of \cite{FHT20}. As $Y_T=0$, the exponential moment required there is precisely \eqref{eq:bsdemoment}.  Hence, we can obtain a solution with $$\E\left[\sup_{0\leq t\leq T}\exp\left(k|Y_t|+k\int_0^t a_s\dd s\right)\right]<+\infty \text{~~and~~} \E\big[\int_0^T|Z_t|^2\dd t\big]<+\infty.$$Since $a\geq0$,   \eqref{eq:bsdeclass} holds. Finally, since $a_t\leq |g(0)-\delta\beta|+m_t$,  one has $$\E\big[e^{k\int_0^T a_t\dd t}\big]\leq e^{Tk|g(0)-\delta\beta|}\E[e^{k\int_0^T m_t\dd t}],$$which proves the last claim. \hfill$\Box$

\end{document}